\documentclass[aps,prd,preprint,superscriptaddress,longbibliography]{revtex4-2}
\usepackage[utf8]{inputenc}
\usepackage[T1]{fontenc}
\usepackage{lmodern}
\usepackage[margin=2.35cm]{geometry}
\usepackage{setspace}
\usepackage{microtype}
\usepackage{amsmath,amssymb,amsfonts,mathtools}
\usepackage{bm}
\usepackage{graphicx}
\graphicspath{{figures/}}
\usepackage{booktabs}
\usepackage{multirow}
\usepackage{array}
\usepackage{hyperref}
\usepackage[nameinlink,capitalise,noabbrev]{cleveref}
\usepackage{enumitem}
\usepackage{xcolor}
\usepackage{placeins}
\hypersetup{
    colorlinks=true,
    linkcolor=blue!60!black,
    citecolor=blue!60!black,
    urlcolor=blue!60!black
}
\newcommand{\dd}{\mathrm{d}}
\begin{document}
\title{Relativistic Perturbations in Interacting Mass-to-Horizon Entropic Cosmology}

\author{Tomasz Denkiewicz}
\email{tomasz.denkiewicz@usz.edu.pl}
\affiliation{Institute of Physics, University of Szczecin, Wielkopolska 15, 70-451 Szczecin, Poland}
\author{Shafqat Ali}
\email{shafqat.ali@phd.usz.edu.pl}
\affiliation{Institute of Physics, University of Szczecin, Wielkopolska 15, 70-451 Szczecin, Poland}
\begin{abstract}
	We construct a closed relativistic scalar perturbation theory for
	interacting Mass-to-Horizon Entropic Cosmology (MHEC). The effective
	entropic contribution is an interacting vacuum whose homogeneous
	relation \(\rho_e\propto H^{3-n}\) is promoted to the local relation \(\rho_e\propto(\Theta_{\mathsf M}/3)^{3-n}\), where
	\(\Theta_{\mathsf M}\) is the expansion of the material energy frame.
	This law fixes the vacuum current, while the associated energy and momentum transfer is divided
	between pressureless matter and radiation proportionally to their
	local enthalpy densities.	The vacuum perturbation is determined algebraically, giving a closed system of five evolution equations. We verify the background and perturbation constraints and confirm
	agreement with an independent \(\Lambda\)CDM solver at the exact
	\(n=3\) endpoint. The tested sequence near this endpoint is
	consistent with a leading linear response in \(3-n\). Away from the
	endpoint, the response is strongly scale dependent. For the \(n=2.8\)
	benchmark, the larger sampled wavenumbers exhibit a turnover
	followed by declining positive comoving matter contrasts, while the
	longest sampled mode continues to grow. Thus the specified covariant
	completion predicts a change in the late time growth dynamics whose
	magnitude depends on both the interaction parameter and the wavenumber.
\end{abstract}

\maketitle

\section{Introduction}

The observed late-time acceleration of the Universe continues to motivate the
search for alternatives to a fundamental cosmological constant, $\Lambda$. Among
such alternatives, entropic cosmology, originally introduced as an entropic-force
modification of the Friedmann dynamics
\cite{EassonFramptonSmoot2011,EassonFramptonSmoot2012}, and its generalized
horizon-entropy extensions have attracted considerable attention as
holographically motivated scenarios in which the effective dark-energy sector is
associated with thermodynamic properties of a cosmological horizon
\cite{LymperisSaridakis2018,Saridakis2020,LymperisBasilakosSaridakis2021,
	ZamoraTsallis2022,NojiriOdintsovPaul2022,GengHsuLuYin2020,
	BasilakosLymperisPetronikolouSaridakis2024,105017296233}. Within the broader
gravity--thermodynamics program, the idea that gravitational and cosmological
dynamics may emerge from horizon thermodynamics goes back to Jacobson's
derivation of the Einstein equations from the Clausius relation and to Cai and
Kim's derivation of the Friedmann equations from the first law applied to the
FRW apparent horizon \cite{Jacobson1995,CaiKim2005}. Related developments based
on the thermodynamics of apparent horizons further clarified the connection
between horizon first-law relations, mass-like functions, and Friedmann dynamics
\cite{GongWang2007}. The original entropic-force models used the Bekenstein--Hawking entropy and the
Hawking temperature on the cosmological horizon to generate additional terms in
the Friedmann and acceleration equations
\cite{EassonFramptonSmoot2011,EassonFramptonSmoot2012}. This idea was further
developed in phenomenological entropic-force and $\Lambda(t)$-type cosmologies,
including non-adiabatic-like accelerated expansion scenarios and models based on
generalized black-hole entropy
\cite{KomatsuKimura2013,KomatsuKimura2014,KomatsuKimura2014LambdaType}. However, the
canonical Bekenstein--Hawking entropic-force contribution was found to face
serious difficulties in reproducing the observed cosmic dynamics, including the
growth of matter perturbations
\cite{BasilakosPolarskiSola2012,BasilakosSola2014}. This is one of the main
reasons why the perturbation sector, rather than the background expansion alone,
provides the decisive test of entropic cosmologies.

A large part of the recent literature has explored the entropic idea by
replacing the Bekenstein--Hawking entropy with generalized entropy
functionals. In this way, the modified Friedmann equations acquire additional
terms that may be interpreted as an effective dark-energy sector. This strategy
has been developed, in particular, for Tsallis, Barrow, and Kaniadakis horizon
entropies
\cite{LymperisSaridakis2018,Saridakis2020,LymperisBasilakosSaridakis2021}.
Related but conceptually distinct constructions based on thermodynamically
consistent entropy and temperature assignments on the Hubble screen were
investigated in \cite{ZamoraTsallis2022}, while multi-parameter generalized
entropy frameworks and their holographic cosmological counterparts were
developed in \cite{NojiriOdintsovPaul2022}. At the phenomenological level,
generalized-entropic cosmologies have also been confronted with cosmological
data beyond pure background fits \cite{GengHsuLuYin2020}, and late-time
structure growth has been studied in Tsallis cosmology through an effective
matter-overdensity equation with modified friction and effective Newton coupling
\cite{BasilakosLymperisPetronikolouSaridakis2024}.

An important conceptual point in this program is that modifying the entropy
alone is not sufficient unless the thermodynamic relations on the horizon remain
consistent. In particular, combining generalized nonextensive entropies with the
standard Hawking temperature and a linear mass-to-horizon relation may violate
the Clausius relation or lead to an inconsistent mass--energy identification
\cite{NojiriOdintsovFaraoni2021,CimdikerDabrowskiGohar2023EPJC,
	CimidikerDabrowskiGohar2023CQG}. This issue motivated the generalized
mass-to-horizon relation
\(M=\gamma(c^2/G)L^n\),
which provides a thermodynamically consistent way of combining a generalized
horizon entropy with the Hawking temperature
\cite{GoharSalzano2024Foundations,GoharSalzano2024MHR}. The corresponding
generalized entropy scales as $S_n\propto L^{n+1}$, while the associated
entropic density behaves as
\(\rho_e\propto H^{3-n}\).
The limit $n=3$ is therefore special: the entropic density becomes constant and
the background dynamics reduces exactly to the $\Lambda$CDM form. This provides a thermodynamically motivated extension of \(\Lambda\)CDM.

The cosmological consequences of generalized mass-to-horizon constructions
have already been explored at the background and effective-growth levels. In
particular, the modified Friedmann dynamics generated by generalized
mass-to-horizon entropy was shown to be compatible with standard geometrical
probes, and recent analyses have also incorporated growth data in order to test
whether the same entropic mechanism can reproduce the observed evolution of
large-scale structure
\cite{105017296233,DenkiewiczGohar2026MHEC}.
Luciano~\cite{105017296233} studies structure growth and primordial
gravitational waves in a related cosmology derived from generalized
mass-to-horizon entropy. The matter-growth calculation uses the spherical
Top-Hat formalism in the linear regime, with a growth equation derived from
the modified Friedmann and acceleration equations. Here we formulate the
coupled relativistic scalar perturbations of matter, radiation, vacuum, and
the metric for an explicitly specified local interaction law.

More specifically, the cosmology of Luciano~\cite{105017296233}
has separately conserved matter and radiation and recovers
\(\Lambda\)CDM at \(n=\gamma=1\), whereas our interacting-vacuum
branch has its zero-transfer endpoint at \(n=3\).
The late-time estimate \(n\simeq1.1\) quoted there concerns that
different cosmological realization. The proposed sensitivity to
\(n-1<0.05\) is a forecast conditional on a future primordial
gravitational-wave detection with BBO, not a present observational
bound. These results cannot be transferred directly to our model.

The main homogeneous equations of
Denkiewicz and Gohar~\cite{DenkiewiczGohar2026MHEC} agree with ours
after identifying \(\rho_e=(3n-1)\rho_n/2\), where \(\rho_n\)
denotes the entropic density in that work. Their growth treatment
assumes a smooth entropic component on subhorizon scales. In our
completion, vacuum perturbations and momentum transfer follow from
the specified local expansion law, so the background correspondence
does not identify the perturbation models.

The homogeneous expansion history alone does not specify how energy and
momentum are exchanged in an inhomogeneous universe. In interacting
dark-energy theories, the total energy-momentum conservation law is split
according to
\(\nabla_\mu T_A^{\mu\nu}=Q_A^\nu\), with \(\sum_A Q_A^\nu=0\),
and the scalar perturbations depend not only on the background rates $Q_A$, but
also on the covariant structure of $Q_A^\nu$, on the perturbations
$\delta Q_A$, on the momentum-transfer prescription, and on the treatment of
dark-energy perturbations. It is therefore possible for two models that are
almost indistinguishable at the background level to differ substantially once
relativistic perturbations are included.

The need for such a treatment is well known from the broader
interacting-dark-energy (IDE) literature. IDE models have been widely studied as
possible phenomenological solutions to the $H_0$ and $\sigma_8$ tensions
\cite{S2212686420300601}. However, their perturbation sector is delicate.
Standard fluid implementations may suffer from large-scale non-adiabatic
instabilities, gauge subtleties, and prescription dependence, especially when
the dark-energy equation of state is close to $-1$ and the direction of energy
flow is unfavorable \cite{Valiviita2008,Clemson2012}. These difficulties have
motivated the development of parameterized post-Friedmann approaches to dark
energy and interacting dark energy, which provide a controlled way to treat
cases where the naive fluid description becomes ill behaved
\cite{Hu2008PPF,FangHuLewis2008,LiZhangZhang2014PPFIDE}. Related relativistic
perturbation analyses in non-standard dark-energy scenarios, including
effective phantom dark energy, generalized axion-like dark energy, smooth
sign-switching dark-energy models, and relativistic corrections to structure
growth, also show that the perturbative viability of a model cannot be inferred
from its background evolution alone
\cite{ABM2017,S2212686425000408,S221268642500161X,S221268642500322X,
	85099357330}.
The present work addresses this missing step by specifying one explicit
covariant completion of interacting Mass-to-Horizon Entropic Cosmology
(MHEC). As emphasized in the general interacting-vacuum framework, a
consistent perturbation theory for inhomogeneous vacuum energy requires
a covariant prescription for its local density, or equivalently for the
energy-transfer four-vector \cite{WandsDeSantiagoWang2012}. A direct
precedent is the decaying-vacuum model of Zimdahl et al., who adopt the
local law \(\rho_X=\sigma\Theta/3\), with constant \(\sigma\), and
derive the non-adiabatic perturbations of a pressureless-matter--vacuum
system with baryons and radiation neglected
\cite{ZimdahlEtAl2011DecayingVacuum}. A related use of the local expansion
scalar to express a background dark-sector scaling relation in covariant form appears
in Ref.~\cite{VomMarttensEtAl2017}, where the expansion of the total
cosmic flow governs a scaling law for the dark-matter--dark-energy
density ratio.

In the present completion, the homogeneous MHEC density relation is
promoted to \(\rho_e\propto(\Theta_{\mathsf M}/3)^{3-n}\), where
\(\Theta_{\mathsf M}\) is the expansion of the material energy frame
defined by the combined matter and radiation stress tensor. Treating
the entropic component as an interacting vacuum fixes its current to
\(Q_e^\mu=-\nabla^\mu\rho_e\). We distribute the compensating material
current according to the local enthalpy fractions, reproducing the
established background transfer rates without an additional free
function. These prescriptions jointly determine the vacuum perturbation
and the temporal and spatial transfer terms.

The resulting theory is a covariant macroscopic completion, whose
predictions depend on the chosen local law and species split. It is not
a unique microscopic derivation from horizon thermodynamics. The vacuum
has no independent velocity or sound speed, so the usual instability
analysis for a generic dark energy fluid cannot be applied directly.
The gradient terms introduced by the local expansion law require
explicit tests of the resulting perturbations. We therefore examine the preservation
of the gravitational constraints during evolution, the exact \(n=3\) endpoint, and the scale and
parameter dependence of the material and metric response.

The paper is organized as follows. In Sec.~\ref{sec:background} we review the
interacting MHEC background and its physical $n=3$ endpoint. In
Sec.~\ref{sec:perturbations} we derive the covariant local-expansion completion
and reduce it to a closed scalar system. Section~\ref{sec:numerics} describes
the numerical implementation, initial conditions, growth variables, and
validation tests. Section~\ref{sec:results} presents the background evolution,
scale- and parameter-dependent perturbation response, and late-time
comoving growth. The detailed covariant-consistency and endpoint tests
are presented in Appendix~\ref{app:response_diagnostics}.
The physical interpretation and scope
of the calculation are discussed in Sec.~\ref{sec:discussion}, and
Sec.~\ref{sec:conclusions} presents the conclusions.
Appendices~\ref{app:implementation} and
\ref{app:initial_conditions_growth} collect the implementation-level
reduction, initial conditions, and precise diagnostic definitions.

\section{Interacting MHEC Background}
\label{sec:background}

\subsection{Background equations}

We consider the cosmological framework that we shall refer to as
\emph{Mass-to-Horizon Entropic Cosmology} (MHEC), based on the generalized
mass-to-horizon relation introduced in entropic cosmology
\cite{GoharSalzano2024MHR,DenkiewiczGohar2026MHEC}.
In this approach, the Hubble horizon
\begin{equation}
	L=\frac{c}{H}
\end{equation}
is treated as the relevant holographic boundary and is endowed with the Hawking
temperature
\begin{equation}
	T=\frac{\hbar c}{2\pi k_B L}.
\end{equation}
The starting point of the model is the generalized mass-to-horizon relation
\begin{equation}
	M=\gamma \frac{c^2}{G}L^n,
	\label{eq:mhr}
\end{equation}
where \(n\) is a dimensionless parameter and \(\gamma\) has dimensions
\(({\rm length})^{1-n}\). From the Clausius relation and the Hawking temperature,
one obtains the generalized entropy, with \(l_p^2=G\hbar/c^3\),
\begin{equation}
	S_n=\frac{2\pi k_B n\gamma}{(n+1)\,l_p^2}L^{n+1},
	\label{eq:Sn}
\end{equation}
which provides a thermodynamically consistent horizon-entropy framework \cite{GoharSalzano2024Foundations} for
generalized entropic cosmologies \cite{GoharSalzano2024MHR,DenkiewiczGohar2026MHEC}.

The corresponding entropic force and thermodynamic entropic pressure are
\begin{equation}
	F_n=-\,T\frac{dS_n}{dL}
	=-\gamma n \frac{c^4}{G}L^{\,n-1},
\end{equation}
\begin{equation}
	p_e^{\rm therm}=\frac{F_n}{A}
	=-\gamma n \frac{c^4}{4\pi G}L^{\,n-3},
	\qquad A=4\pi L^2.
	\label{eq:pe}
\end{equation}
It is convenient to rewrite this contribution in an effective-fluid form by introducing
the entropic energy density
\begin{equation}
	\rho^{(\gamma)}_e(H)=\gamma \frac{c^{\,n-1}}{4\pi G}H^{\,3-n},
	\label{eq:rho_e_gamma}
\end{equation}
so that
\begin{equation}
	p_e^{\rm therm}=-c^2 n\,\rho^{(\gamma)}_e.
	\label{eq:pe_rhoe}
\end{equation}
The gravitating entropic contribution is described by the effective
density
\begin{equation}
	\alpha_n\equiv\frac{3n-1}{2},
	\qquad
	\rho_e\equiv\rho_{e,\mathrm{eff}}
	=\alpha_n\rho_e^{(\gamma)}.
	\label{eq:rho_e_eff}
\end{equation}

The thermodynamic quantities
\(\rho_e^{(\gamma)}\) and \(p_e^{\rm therm}\) characterize the
horizon construction before the modified background equations are
rewritten in Einstein form. In that Einstein-form decomposition, the
entropic contribution is represented by the effective vacuum tensor
\begin{equation}
	T_{e,\mathrm{eff}}^{\mu\nu}
	=
	-\rho_e c^2 g^{\mu\nu}.
	\label{eq:entropic_vacuum_tensor}
\end{equation}
Consequently, its effective gravitational pressure and
equation-of-state parameter are
\begin{equation}
	p_e=-\rho_e c^2,
	\qquad
	w_e\equiv\frac{p_e}{\rho_e c^2}=-1.
	\label{eq:we_eff_main}
\end{equation}
This effective gravitational pressure differs from the thermodynamic
pressure in Eq.~\eqref{eq:pe_rhoe}. The latter characterizes the horizon
construction and is not the equation of state of the effective vacuum.
The time dependence of \(\rho_e\) is instead sustained by energy
exchange, as specified below.

The modified Friedmann equation can then be written as
\begin{align}
	H^2
	 & =
	\frac{8\pi G}{3}\left(\rho_m+\rho_r\right)
	+\frac{4\pi G}{3}(3n-1)\rho_e^{(\gamma)}
	\nonumber \\
	 & =
	\frac{8\pi G}{3}
	\left(\rho_m+\rho_r+\rho_e\right).
	\label{eq:friedmann_gamma}
\end{align}
This reduces to the standard \(\Lambda\)CDM form in the limit \(n=3\)
\cite{GoharSalzano2024MHR}.

At this stage the model still contains the parameter \(\gamma\).
However, \(\gamma\) is not independent once the present-day effective
entropic density is specified. Using
\(\rho_{\mathrm{crit},0}=3H_0^2/(8\pi G)\), we obtain
\begin{equation}
	\Omega_{e0}
	\equiv
	\frac{\rho_{e0}}{\rho_{\mathrm{crit},0}}
	=
	\frac{3n-1}{3}\,
	\gamma c^{\,n-1}H_0^{\,1-n}.
	\label{eq:omegae0_gamma}
\end{equation}
Therefore,
\begin{equation}
	\gamma
	=
	\frac{3}{3n-1}\,
	\Omega_{e0}c^{\,1-n}H_0^{\,n-1}.
	\label{eq:gamma_from_omegae0}
\end{equation}
The effective entropic density can consequently be written as
\begin{equation}
	\rho_e(H)
	=
	\rho_{\mathrm{crit},0}\,
	\Omega_{e0}E^{\,3-n},
	\qquad
	E(a)\equiv\frac{H(a)}{H_0}.
	\label{eq:rho_e_reduced}
\end{equation}
Equation~\eqref{eq:rho_e_reduced} is a homogeneous relation. Its local
covariant completion is specified in
Sec.~\ref{subsec:local_expansion_completion} by replacing \(3H\) with
the scalar expansion \(\Theta_{\mathsf M}\) of the material energy frame.
Thus \(\gamma\) is absorbed into \(\Omega_{e0}\) and does not appear
as an independent parameter in the reduced background description.
For a spatially flat model one has
\begin{equation}
	\Omega_{e0}=1-\Omega_{m0}-\Omega_{r0}.
	\label{eq:flatness}
\end{equation}

For numerical work we introduce
\begin{equation}
	x\equiv \ln a,
	\qquad
	\mathcal{H}\equiv\frac{\mathcal{H}_{\rm phys}}{H_0}=aE,
\end{equation}
together with the rescaled densities
\begin{equation}
	\tilde\Omega_m\equiv \frac{\rho_m}{\rho_{\mathrm{crit},0}},
	\qquad
	\tilde\Omega_r\equiv \frac{\rho_r}{\rho_{\mathrm{crit},0}},
	\qquad
	\tilde\Omega_e\equiv \frac{\rho_e}{\rho_{\mathrm{crit},0}}.
\end{equation}
Using Eq.~\eqref{eq:rho_e_reduced}, the entropic component is simply
\begin{equation}
	\tilde\Omega_e(x)=\Omega_{e0}E^{\,3-n}(x).
	\label{eq:Omegae_tilde}
\end{equation}
Combining Eqs.~\eqref{eq:friedmann_gamma} and
\eqref{eq:Omegae_tilde}, the dimensionless Friedmann equation takes
the form of the algebraic constraint
\begin{equation}
	E^2(x)
	=
	\tilde\Omega_m(x)
	+
	\tilde\Omega_r(x)
	+
	\tilde\Omega_e(x).
	\label{eq:friedmann_constraint}
\end{equation}

In the interacting background parameterization adopted in the present work the evolution equations are written as
\begin{equation}
	\frac{dE}{dx}
	=
	-\frac{3}{2E}
	\left(
	\tilde\Omega_m+\frac{4}{3}\tilde\Omega_r
	\right),
	\label{eq:Eeq}
\end{equation}
\begin{equation}
	\frac{d\tilde\Omega_m}{dx}
	=
	\left[
		-3+\tilde A_m E^{\,1-n}
		\right]\tilde\Omega_m,
	\label{eq:Omegam_tilde_eq}
\end{equation}
\begin{equation}
	\frac{d\tilde\Omega_r}{dx}
	=
	\left[
		-4+\tilde A_r E^{\,1-n}
		\right]\tilde\Omega_r,
	\label{eq:Omegar_tilde_eq}
\end{equation}
with
\begin{equation}
	\tilde A_m=\frac{3}{2}(3-n)\,\Omega_{e0},
	\qquad
	\tilde A_r=2(3-n)\,\Omega_{e0}.
	\label{eq:Atilde_defs}
\end{equation}
The coefficients in Eq.~\eqref{eq:Atilde_defs} are fixed by
compatibility with the algebraic Friedmann constraint:
Eqs.~\eqref{eq:Eeq}--\eqref{eq:Omegar_tilde_eq}, together with
Eq.~\eqref{eq:Omegae_tilde}, preserve
Eq.~\eqref{eq:friedmann_constraint} throughout the background
evolution. An explicit verification is given in
Appendix~\ref{app:background_variables}.
The corresponding fractional densities with respect to the instantaneous critical density are
\begin{equation}
	\Omega_m=\frac{\tilde\Omega_m}{E^2},
	\qquad
	\Omega_r=\frac{\tilde\Omega_r}{E^2},
	\qquad
	\Omega_e=\frac{\tilde\Omega_e}{E^2}.
	\label{eq:Omega_fractions}
\end{equation}
Since \(p_e=-\rho_ec^2\), the formal adiabatic ratio
\(p_{e,x}/(c^2\rho_{e,x})=-1\) wherever \(\rho_{e,x}\neq0\).
This ratio is not a propagation speed; the perturbations are determined
by the covariant interaction law derived in Sec.~\ref{sec:perturbations}.
\subsection{Interaction rates}

We distinguish the cosmic-time transfer rates \(\bar Q_A\) from their
conformal-time counterparts
\begin{equation}
	\mathcal Q_A\equiv a\bar Q_A.
\end{equation}
The background balance equations are
\begin{align}
	\dot{\rho}_m+3H\rho_m & = \bar Q_m,
	\\
	\dot{\rho}_r+4H\rho_r & = \bar Q_r,
	\\
	\dot{\rho}_e          & = \bar Q_e,
	\qquad
	\bar Q_e=-(\bar Q_m+\bar Q_r).
	\label{eq:background_transfer_balance}
\end{align}
The dimensionless transfer rate is independent of whether cosmic or
conformal time is used:
\begin{equation}
	q_A
	\equiv
	\frac{\bar Q_A}{H\rho_A}
	=
	\frac{\mathcal Q_A}
	{\mathcal H_{\rm phys}\rho_A},
	\qquad
	\mathcal H_{\rm phys}=aH.
	\label{eq:q_definition_main}
\end{equation}
For matter and radiation the physical MHEC branch gives
\begin{equation}
	q_m
	=
	\tilde A_mE^{\,1-n},
	\qquad
	q_r
	=
	\tilde A_rE^{\,1-n}.
	\label{eq:Qm_Qr_rates}
\end{equation}
Total energy conservation then fixes the entropic rate:
\begin{equation}
	q_e
	=
	-\frac{\tilde A_m\Omega_m+\tilde A_r\Omega_r}
	{\Omega_{e0}}
	=
	(3-n)\frac{\mathrm{d}\ln E}{\mathrm{d}x}.
	\label{eq:Qe_rate}
\end{equation}
For \(n<3\), one has \(q_m>0\), \(q_r>0\), and \(q_e<0\).
The entropic vacuum therefore supplies energy to the matter and
radiation sectors. All three rates vanish continuously as \(n\to3\).

\subsection{Physical \texorpdfstring{$n=3$}{n=3} endpoint}
\label{subsec:n3_background_limit}

The physical continuous endpoint of the interacting MHEC branch is
\(n=3\). In this case
\begin{equation}
	\tilde A_m\to0,
	\qquad
	\tilde A_r\to0,
	\qquad
	\tilde\Omega_e(x)\to\Omega_{e0},
\end{equation}
so that all transfer rates vanish, the effective vacuum density becomes
constant, and the background reduces to \(\Lambda\)CDM. The same
zero-transfer situation is obtained trivially for \(\Omega_{e0}=0\).
For the same present-day density fractions, the exact endpoint obeys
\begin{equation}
	E_{n=3}^2(a)
	=
	\Omega_{r0}a^{-4}
	+\Omega_{m0}a^{-3}
	+\Omega_{e0}.
	\label{eq:n3_background_exact}
\end{equation}
This exact solution is used as the physical reference in all
perturbative comparisons below.

\section{Relativistic Perturbation Framework}
\label{sec:perturbations}
We work in Newtonian gauge and neglect anisotropic stress, following the
standard treatment of scalar cosmological perturbations
\cite{Bardeen1980,KodamaSasaki1984,MaBertschinger1995}. The line element is
\begin{equation}
	\dd s^2=a^2(\eta)
	\left[
		-(1+2\Psi)\dd\eta^2
		+(1-2\Psi)\dd\bm{x}^2
		\right].
\end{equation}
Throughout this section we use \(x=\ln a\), denote derivatives with
respect to \(x\) by a subscript \(x\), and write
\(\mathcal H=aE\) for the dimensionless conformal Hubble rate. We set
\(c=1\) in the perturbation equations.

The effective vacuum tensor in Eq.~\eqref{eq:entropic_vacuum_tensor}
constrains the interaction current through
\begin{equation}
	Q_e^\nu
	\equiv
	\nabla_\mu T_e^{\mu\nu}
	=
	-\nabla^\nu\rho_e,
	\qquad
	\sum_{A=r,m,e}Q_A^\nu=0.
	\label{eq:vacuum_current_main}
\end{equation}
An interacting vacuum has a density perturbation but no independent
four-velocity, momentum density, Euler equation, or rest-frame sound
speed \cite{WandsDeSantiagoWang2012}. At first order the vacuum identity
also fixes
\begin{equation}
	\delta p_e=-\delta\rho_e,
	\qquad
	\delta T^0{}_{e i}=0,
	\qquad
	\pi_e=0.
	\label{eq:vacuum_perturbative_stress_main}
\end{equation}

\subsection{Covariant local-expansion completion}
\label{subsec:local_expansion_completion}

Let
\begin{equation}
	T_{\mathsf M}^{\mu\nu}
	\equiv T_m^{\mu\nu}+T_r^{\mu\nu}
\end{equation}
and define \(u_{\mathsf M}^{\mu}\) as the future-directed unit timelike
energy-frame eigenvector,
\begin{equation}
	T_{\mathsf M}{}^\mu{}_\nu u_{\mathsf M}^{\nu}
	=
	-\rho_{\mathsf M}u_{\mathsf M}^{\mu},
	\qquad
	u_{\mathsf M}^{\mu}u^{\mathsf M}_{\mu}=-1.
	\label{eq:material_energy_frame_main}
\end{equation}
Its local expansion scalar is
\begin{equation}
	\Theta_{\mathsf M}
	\equiv\nabla_\mu u_{\mathsf M}^{\mu}.
	\label{eq:material_expansion_main}
\end{equation}
On the FLRW background,
\(\bar\Theta_{\mathsf M}=3H\). On the expanding branch
\(\Theta_{\mathsf M}>0\), we define
\begin{equation}
	\rho_e(\Theta_{\mathsf M})
	=
	\rho_{\mathrm{crit},0}\Omega_{e0}
	\left(
	\frac{\Theta_{\mathsf M}}{3H_0}
	\right)^{3-n}.
	\label{eq:local_vacuum_density_main}
\end{equation}
This is a covariant macroscopic constitutive completion of the
homogeneous MHEC relation and reproduces
Eq.~\eqref{eq:rho_e_reduced} exactly on the background.

For later convenience, we define
\begin{equation}
	\beta\equiv3-n,
	\qquad
	\chi\equiv\frac{E_x}{E}
	=-\frac32\Omega_m-2\Omega_r .
	\label{eq:beta_chi_main}
\end{equation}
The complete vacuum current is fixed by
\begin{equation}
	Q_e^\mu
	=
	-\nabla^\mu\rho_e
	=
	-\beta\frac{\rho_e}{\Theta_{\mathsf M}}
	\nabla^\mu\Theta_{\mathsf M}.
	\label{eq:local_vacuum_current_main}
\end{equation}
Because \(Q_{e\mu}\) is an exact gradient, it obeys
\begin{equation}
	\nabla_{[\mu}Q_{e\nu]}=0.
	\label{eq:vacuum_integrability_main}
\end{equation}
Thus the spatial and temporal parts of the interaction current cannot
be prescribed independently.

The scalar law \(\rho_e(\Theta_{\mathsf M})\) fixes the total material
current but does not, by itself, fix its division between matter and
radiation. We complete the model by defining
\begin{equation}
	J^\mu\equiv-Q_e^\mu=\nabla^\mu\rho_e
\end{equation}
and using the local enthalpy fractions
\begin{equation}
	\xi_m
	=
	\frac{\rho_m+p_m}
	{(\rho_m+p_m)+(\rho_r+p_r)}
	=
	\frac{3\rho_m}{3\rho_m+4\rho_r},
	\qquad
	\xi_r
	=
	\frac{4\rho_r}{3\rho_m+4\rho_r},
	\label{eq:local_transfer_weights_main}
\end{equation}
where \(p_m=0\), \(p_r=\rho_r/3\), and
\(\xi_m+\xi_r=1\). The individual material currents are
\begin{equation}
	Q_m^\mu=\xi_mJ^\mu,
	\qquad
	Q_r^\mu=\xi_rJ^\mu,
	\qquad
	Q_m^\mu+Q_r^\mu+Q_e^\mu=0.
	\label{eq:local_current_split_main}
\end{equation}
This enthalpy split is an explicit additional part of the macroscopic
completion. It is minimal in the sense that it introduces no new free
function and exactly reproduces the background interaction rates.

Within Einstein gravity and the assumed material perfect-fluid and
interacting-vacuum stress tensors, the local density law
\eqref{eq:local_vacuum_density_main} and the weights and full-current
split \eqref{eq:local_transfer_weights_main}--
\eqref{eq:local_current_split_main} are constitutive choices.
The material energy frame is defined by
Eq.~\eqref{eq:material_energy_frame_main}; using its expansion as the
argument of the vacuum density is a model assumption, not a consequence
of the homogeneous density law. The gradient identity for the vacuum
current and its integrability follow from the vacuum stress tensor.
The vacuum-density and transfer perturbations and the material
evolution equations are then derived by linearization, conservation,
and the Einstein equations once these choices are specified.

Indeed,
\begin{equation}
	-\bar Q_e
	=
	-\dot\rho_e
	=
	\beta H\Omega_{e0}E^{1-n}
	\left(
	\frac32\rho_m+2\rho_r
	\right),
	\label{eq:background_total_current_from_theta_main}
\end{equation}
and therefore
\begin{equation}
	\bar Q_m
	=
	H\rho_m\tilde A_mE^{1-n},
	\qquad
	\bar Q_r
	=
	H\rho_r\tilde A_rE^{1-n},
	\label{eq:background_split_recovery_main}
\end{equation}
with the coefficients in Eq.~\eqref{eq:Atilde_defs}. Equivalently,
\begin{equation}
	q_e=\beta\chi,
	\qquad
	q_m=\frac32\beta\Omega_e,
	\qquad
	q_r=2\beta\Omega_e,
	\label{eq:local_q_rates_main}
\end{equation}
and
\begin{equation}
	\Omega_mq_m+\Omega_rq_r+\Omega_eq_e=0.
	\label{eq:q_weighted_conservation_main}
\end{equation}

At linear scalar order the material-frame velocity potential is
\begin{equation}
	v_{\mathsf M}
	=
	\frac{
		\Omega_mv_m+\frac43\Omega_rv_r
	}{
		\Omega_m+\frac43\Omega_r
	}.
	\label{eq:vM_main}
\end{equation}
Adding the vacuum tensor, which is proportional to the identity in
mixed form, does not change this energy-frame eigenvector.
To express the enthalpy weighting in Eq.~\eqref{eq:vM_main}
and the associated Einstein momentum constraint in compact form,
we define the material enthalpy density normalized to the total
background energy density,
\begin{equation}
	\mathcal W
	\equiv
	\Omega_m+\frac43\Omega_r
	=
	1+w_{\rm tot},
	\qquad
	w_{\rm tot}=\frac13\Omega_r-\Omega_e.
	\label{eq:material_enthalpy_main}
\end{equation}
In Newtonian gauge, the fractional perturbation of the material
expansion scalar is
\begin{equation}
	\mathcal D
	\equiv
	\frac{\delta\Theta_{\mathsf M}}{\bar\Theta_{\mathsf M}}
	=
	-(\Psi+\Psi_x)
	-\frac{k^2}{3\mathcal H}v_{\mathsf M}.
	\label{eq:deltaThetaM_main}
\end{equation}
Linearizing Eq.~\eqref{eq:local_vacuum_density_main} gives
\begin{equation}
	\delta_e
	\equiv
	\frac{\delta\rho_e}{\bar\rho_e}
	=
	\beta\mathcal D.
	\label{eq:deltae_local_expansion_main}
\end{equation}
Thus \(\delta_e\) is an algebraically determined perturbation, not an
independent propagating degree of freedom.

The total density source and the \(00\) Einstein constraint are
\begin{equation}
	\delta_{\rm tot}
	=
	\Omega_r\delta_r+\Omega_m\delta_m+\Omega_e\delta_e,
	\label{eq:delta_tot_main}
\end{equation}
\begin{equation}
	\Psi_x
	=
	-\Psi\left(
	1+\frac{k^2}{3\mathcal H^2}
	\right)
	-\frac12\delta_{\rm tot}.
	\label{eq:psi_x_main}
\end{equation}
The independent momentum constraint is
\begin{equation}
	\Psi_x+\Psi
	=
	-\frac32\mathcal H\mathcal Wv_{\mathsf M}.
	\label{eq:einstein_momentum_constraint_main}
\end{equation}
It is imposed on the initial data and subsequently used as a
constraint-propagation test, rather than as a second evolution equation
for \(\Psi\).

Combining Eqs.~\eqref{eq:deltaThetaM_main}--\eqref{eq:psi_x_main},
we define
\begin{equation}
	\mathcal A
	\equiv
	1-\frac{\beta}{2}\Omega_e,
	\qquad
	\mathcal N
	\equiv
	\frac12\left(
	\Omega_m\delta_m+\Omega_r\delta_r
	\right)
	+\frac{k^2}{3\mathcal H^2}\Psi
	-\frac{k^2}{3\mathcal H}v_{\mathsf M}.
	\label{eq:A_N_main}
\end{equation}
Then
\begin{equation}
	\mathcal D=\frac{\mathcal N}{\mathcal A},
	\qquad
	\delta_e=\beta\frac{\mathcal N}{\mathcal A}.
	\label{eq:deltae_algebraic_main}
\end{equation}
The algebraic reduction requires \(\mathcal A\neq0\).
For positive component densities in a flat background,
\(0\leq\Omega_e\leq1\) implies
\(\mathcal A\geq(n-1)/2>0\) for \(1<n\leq3\).
This ensures regularity of the algebraic reconstruction on the branch
considered here; it is not a general perturbative-stability criterion.

The differential state vector can therefore be taken as
\begin{equation}
	\bm y
	=
	(\delta_r,v_r,\delta_m,v_m,\Psi),
	\label{eq:state_vector_main}
\end{equation}
with \(\delta_e\) reconstructed from
Eq.~\eqref{eq:deltae_algebraic_main}.

\subsection{Transfer perturbations and closed scalar system}

Let \(v_Q\) denote the scalar potential of the spatial-to-temporal
ratio of the gradient current; it is not a vacuum velocity. Here a prime
means differentiation with respect to dimensionless conformal time
\(\widehat\eta=H_0\eta_{\rm phys}\), with the velocity normalization
specified in Appendix~\ref{app:perturbation_variables}. The spatial part of Eq.~\eqref{eq:local_vacuum_current_main} gives
\begin{equation}
	\delta\rho_e=-\rho_e'v_Q,
	\qquad
	v_Q
	=
	-\frac{\delta_e}{\mathcal Hq_e}
	=
	-\frac{\mathcal D}{\mathcal H\chi}.
	\label{eq:vacuum_spatial_constraint_main}
\end{equation}
Because both material currents are scalar multiples of
\(J^\mu\),
\begin{equation}
	v_{Q_m}=v_{Q_r}=v_Q.
	\label{eq:species_current_velocity_main}
\end{equation}
In general \(v_Q\neq v_{\mathsf M}\); hence this model is not equivalent
to imposing \(Q_A^\mu\parallel u_{\mathsf M}^\mu\).

Equation~\eqref{eq:species_current_velocity_main} is therefore a
consequence of the full-current split
\eqref{eq:local_current_split_main}, not an independent assumption.
Alternative completions can preserve the same FLRW history.
Replacing \(\Theta_{\mathsf M}\) by
\(\Theta_m=\nabla_\mu u_m^\mu\) in the vacuum-density law leaves
its background value unchanged, since both expansions equal \(3H\),
but can change its perturbation when the material velocities differ.
The local weights can instead be shifted by opposite covariant
corrections, \(\xi_m\to\xi_m+\Delta\xi\) and
\(\xi_r\to\xi_r-\Delta\xi\), with \(\overline{\Delta\xi}=0\).
This can change transfer perturbations while retaining
Eq.~\eqref{eq:species_current_velocity_main} if both currents remain
proportional to \(J^\mu\). To change that relation, one can introduce
an equal and opposite material momentum exchange,
\[
	Q_m^\mu=\xi_mJ^\mu+F^\mu,\qquad
	Q_r^\mu=\xi_rJ^\mu-F^\mu,
	\qquad u_{{\mathsf M}\mu}F^\mu=0,
	\qquad \overline F^\mu=0.
\]
This preserves the total transfer and the background while changing
the individual momentum transfers. Requiring \(F^\mu=0\) at \(n=3\)
also preserves the noninteracting endpoint. These examples illustrate
the freedom in the completion; their dynamics and stability have not
been analysed here. All numerical results use the density law and
current split specified in
Eqs.~\eqref{eq:local_vacuum_density_main},
\eqref{eq:local_transfer_weights_main} and
\eqref{eq:local_current_split_main}.

The temporal part of the same gradient current fixes
\begin{equation}
	\mathcal R_e
	\equiv
	\frac{\delta\bar Q_e}{\bar Q_e}
	=
	\delta_e-\Psi+\frac{\delta_{e,x}}{q_e}.
	\label{eq:vacuum_temporal_constraint_main}
\end{equation}
At linear order, perturbations of the local splitting weights are
\begin{equation}
	\frac{\delta\xi_m}{\xi_m}
	=
	\xi_r(\delta_m-\delta_r),
	\qquad
	\frac{\delta\xi_r}{\xi_r}
	=
	\xi_m(\delta_r-\delta_m).
	\label{eq:weight_perturbations_main}
\end{equation}
It follows that
\begin{align}
	\frac{\delta\bar Q_m}{\bar Q_m}
	 & =
	\mathcal R_e+\xi_r(\delta_m-\delta_r),
	\\
	\frac{\delta\bar Q_r}{\bar Q_r}
	 & =
	\mathcal R_e+\xi_m(\delta_r-\delta_m).
	\label{eq:species_transfer_perturbations_main}
\end{align}
These expressions obey
\begin{equation}
	\frac{\delta\bar Q_e}{\bar Q_e}
	=
	\xi_m\frac{\delta\bar Q_m}{\bar Q_m}
	+
	\xi_r\frac{\delta\bar Q_r}{\bar Q_r}
	\label{eq:weighted_transfer_identity_main}
\end{equation}
identically. This identity follows from total energy conservation and
the local enthalpy split.

The local enthalpy split gives the energy-transfer terms in the
matter and radiation continuity equations a common structure.
To express these terms compactly, we introduce the enthalpy-weighted
material density contrast \(\delta_\xi\) and the common dimensionless
source \(\mathcal S_{\mathsf M}\),
\begin{equation}
	\delta_\xi
	\equiv
	\xi_m\delta_m+\xi_r\delta_r,
	\qquad
	\mathcal S_{\mathsf M}
	\equiv
	\delta_e+\frac{\delta_{e,x}}{q_e}-\delta_\xi.
	\label{eq:common_material_source_main}
\end{equation}
The material perturbation equations are then
\begin{align}
	\delta_{r,x}
	 & =
	\frac43
	\left(
	\frac{k^2}{\mathcal H}v_r+3\Psi_x
	\right)
	+q_r\mathcal S_{\mathsf M},
	\label{eq:radiation_continuity_main}
	\\
	v_{r,x}
	 & =
	-\frac{1}{\mathcal H}
	\left(
	\frac14\delta_r+\Psi
	\right)
	+q_r\left(\frac34v_Q-v_r\right),
	\\
	\delta_{m,x}
	 & =
	\frac{k^2}{\mathcal H}v_m+3\Psi_x
	+q_m\mathcal S_{\mathsf M},
	\\
	v_{m,x}
	 & =
	-\left(
	v_m+\frac{\Psi}{\mathcal H}
	\right)
	+q_m(v_Q-v_m).
	\label{eq:closed_local_expansion_system_main}
\end{align}
There is no vacuum Euler equation. The derivative
\(\delta_{e,x}\) is obtained by differentiating the algebraic relation
\eqref{eq:deltae_algebraic_main}. Using total transfer conservation,
the apparently implicit derivative can be reduced to the explicit
expression given in Eq.~\eqref{eq:app_deltae_x_explicit}. Consequently,
Eqs.~\eqref{eq:psi_x_main},
\eqref{eq:deltae_algebraic_main}, and
\eqref{eq:radiation_continuity_main}--\eqref{eq:closed_local_expansion_system_main}
form a closed explicit
first-order system for the five variables in
Eq.~\eqref{eq:state_vector_main}.

In the exact \(n=3\) limit,
\begin{equation}
	\beta=0,
	\qquad
	Q_A^\mu=0,
	\qquad
	\delta_e=0,
	\qquad
	\delta_{e,x}=0.
	\label{eq:n3_perturbation_limit_main}
\end{equation}
The interaction terms are then set to zero before evaluating expressions
containing \(q_e\) in a denominator. The direction \(v_Q\) of a
vanishing current has no physical significance.

\section{Numerical Setup and Validation Strategy}
\label{sec:numerics}

We evolve the perturbation system on the interacting MHEC background
using the covariant completion specified in
Eqs.~\eqref{eq:material_energy_frame_main}--\eqref{eq:local_current_split_main}.

\subsection{Numerical setup and growth diagnostics}

Initial conditions are imposed deep in the radiation era, at
\(x=x_{\mathrm{ini}}\ll0\), in the super-horizon regime
\(k/\mathcal H_{\mathrm{ini}}\ll1\)
\cite{MaBertschinger1995,MalikWands2005}. For interacting components, the leading super-horizon adiabatic mode is
defined by equality of the individual curvature perturbations,
\begin{equation}
	\zeta_A
	\equiv
	-\Psi-\frac{\delta\rho_A}{\rho_{A,x}}
	=
	-\Psi+
	\frac{\delta_A}{3(1+w_A)-q_A},
	\label{eq:zeta_interacting_main}
\end{equation}
where
\begin{equation}
	\frac{\rho_{A,x}}{\rho_A}
	=
	-3(1+w_A)+q_A.
\end{equation}
For \(n<3\), this gives
\begin{equation}
	\frac{\delta_r}{4-q_r}
	=
	\frac{\delta_m}{3-q_m}
	=
	-\frac{\delta_e}{q_e}
	+\mathcal O\!\left[
		\left(\frac{k}{\mathcal H_{\rm ini}}\right)^2
		\right].
	\label{eq:adiabatic_interacting_main}
\end{equation}

We use the leading radiation era adiabatic density mode specified
in Eq.~\eqref{eq:app_ic_delta_rm}. The common material velocity is
fixed by the Einstein momentum constraint using the finite initial time
expression in Eq.~\eqref{eq:app_exact_initial_velocity}. The initial
vacuum perturbation is reconstructed from
Eq.~\eqref{eq:deltae_algebraic_main}, and
Eq.~\eqref{eq:adiabatic_interacting_main} provides a consistency check.
Appendix~\ref{app:adiabatic_ic} specifies the complete initial state.

During radiation domination,
\(q_m,q_r,\Omega_e\to0\), whereas
\(q_e\to-2\beta\). The local-expansion relation gives
\(\delta_e\to-\beta\Psi_{\rm ini}\), so that the weighted gravitational
source \(\Omega_e\delta_e\) vanishes even though the relative vacuum
perturbation need not vanish. In the physical \(n\to3\) limit,
\(\beta\to0\) and hence \(\delta_e\to0\).

We first solve the background equations and
then evolve the closed perturbation system independently for each
Fourier mode \(k\). The numerical settings for all six wavenumbers are recorded in
Appendix~\ref{app:adiabatic_ic}. Unless stated otherwise, the representative set of Fourier modes used throughout the figures is
\begin{equation}
	k_{\rm phys} = 10^{-3},\,10^{-2},\,1.5\times10^{-2},\,2.0\times10^{-2},\,0.1,\,0.2\; h\,{\rm Mpc}^{-1}.
\end{equation}
The perturbation equations use the dimensionless mode parameter \(k\),
with the Fourier convention and wavenumber normalization specified in
Appendix~\ref{app:wavenumber_convention}.
The modes sample large cosmological scales and probe the gradient
contribution of the selected covariant completion.

Unless stated otherwise, the numerical examples use the fixed fiducial values
\(H_0=67.74\,{\rm km\,s^{-1}\,Mpc^{-1}}\),
\(\Omega_{m0}=0.315\), and \(\Omega_{r0}=9.0\times10^{-5}\),
with flatness fixing \(\Omega_{e0}=1-\Omega_{m0}-\Omega_{r0}\).
These values define a common reference cosmology close to the standard flat
\(\Lambda\)CDM parameters inferred from Planck observations
\cite{Planck2015Parameters,Planck2018Parameters}; they are not obtained from
an observational fit of the present interacting-vacuum model.
The value \(n=2.8\), corresponding to \(\beta=0.2\), is chosen as a
strong-interaction benchmark to make the scale-dependent response clearly
visible, rather than as an observationally preferred value.

For comparison, Table~II of Ref.~\cite{DenkiewiczGohar2026MHEC}
reports the conditional 68\% intervals
\(n=1.50^{+0.55}_{-0.90}\), \(2.4^{+1.5}_{-1.6}\), and
\(2.2\pm1.1\) at fixed \(\log_{10}\gamma=-8,-12,-16\),
respectively, in that work's coupling convention. The value
\(2.8\) lies within the last two intervals, but not the first;
these are not constraints from a joint fit with both \(n\) and
\(\gamma\) free. In our flat pure-power background, \(\gamma\)
is fixed once \(n\), \(H_0\), and the present density fractions
are specified, as shown in Eq.~\eqref{eq:gamma_from_omegae0}.
Together with the different perturbation prescription, this means
that numerical overlap in \(n\) does not establish observational
viability of our complete benchmark.

The parameter scan uses
\begin{equation}
	n=2.8,\,2.9,\,2.95,\,2.98,\,2.99,\,2.995,\,2.999,\,2.9999.
	\label{eq:n_scan_values_main}
\end{equation}
The exact \(n=3\) solution is calculated separately for every Fourier
mode and supplies the physical endpoint reference.
Besides the Newtonian-gauge density contrast, we monitor the
gauge-invariant matter density perturbation on hypersurfaces orthogonal
to the matter flow,
\begin{equation}
	\delta_m^{(\mathrm{com})}
	\equiv
	\Delta_m
	=
	\delta_m+\frac{\rho_m'}{\rho_m}v_m
	=
	\delta_m-(3-q_m)\mathcal H v_m .
	\label{eq:comoving_matter_main}
\end{equation}
Here the prime denotes a derivative with respect to dimensionless conformal time. The final equality
follows from
\(\rho_m'/\rho_m=-(3-q_m)\mathcal H\). For \(q_m=0\), this expression
reduces to the standard result
\(\Delta_m=\delta_m-3\mathcal H v_m\).
For the late-time histories we define
\begin{equation}
	D_{\rm com}(k,z;z_\star)
	=
	\frac{\Delta_m(k,z)}{\Delta_m(k,z_\star)},
	\qquad z_\star=2,
	\label{eq:Dcom_main}
\end{equation}
and the signed logarithmic rate
\begin{equation}
	f_{\rm com}(k,z)
	=
	\frac{\dd\ln|\Delta_m(k,z)|}{\dd\ln a}
	=
	\frac{\Delta_{m,x}}{\Delta_m}.
	\label{eq:fcom_main}
\end{equation}
We evaluate \(\Delta_{m,x}\) analytically from the evolution
equations. The explicit expression and numerical cross-check
are given in Appendix~\ref{app:growth_rate_diagnostics}.
The quantities \(\Delta_m\), \(D_{\rm com}\), and
\(f_{\rm com}\) characterize the evolution of individual
Fourier modes in the effective relativistic matter--radiation
system.

To express the mode-dependent growth in terms of a growth index, we define
\begin{equation}
	\gamma_g(k,z)
	=\frac{\ln f_{\rm com}(k,z)}{\ln\Omega_m(z)},
	\qquad f_{\rm com}>0,\quad \Omega_m>0,\quad\Omega_m\ne1.
	\label{eq:growth_index_main}
\end{equation}
Here \(\Omega_m\) is the instantaneous matter fraction of
Eq.~\eqref{eq:Omega_fractions}. The subscript distinguishes the growth
index from the entropic normalization \(\gamma\). We retain its
dependence on both wavenumber and redshift, without assuming a constant
growth index.

To quantify the deviations of the interacting solutions with
\(n<3\) from the exact \(n=3\) reference, we use the scale-factor
interval \(\mathcal I_a=[10^{-4},1]\).
For \(X\in\{\Delta_m,\Psi\}\), we define the normalized deviation
\begin{equation}
	\epsilon_X(k,a;n)
	=
	\frac{|X(k,a;n)-X(k,a;3)|}
	{\displaystyle\max_{a'\in\mathcal I_a}|X(k,a';3)|}.
	\label{eq:normalized_response_main}
\end{equation}
The denominator is fixed separately for each mode and is constant in time.
Thus \(\epsilon_X\) compares every mode with its own exact-endpoint
amplitude; separations between different \(k\) curves are differences
between mode-wise normalized responses, not between raw Fourier amplitudes.
We also monitor
\begin{equation}
	\mathcal V_e(k,a;n)
	=
	\frac{|\Omega_e(a;n)\delta_e(k,a;n)|}
	{|\Psi_{\rm ini}|},
	\label{eq:vacuum_source_main}
\end{equation}
which measures the vacuum contribution to the density source in the
Einstein equation without assigning physical significance to the raw
relative perturbation \(\delta_e\) alone.

\subsection{Controlled limits and covariant-consistency tests}

We test the exact \(n=3\) case against an independent \(\Lambda\)CDM
solver that evolves the metric potential with the Einstein momentum
equation, whereas the main solver uses the \(00\) equation. This
comparison checks the endpoint with two distinct evolution systems.

Numerical convergence is tested with respect to the initial time,
solver tolerances, and the time sampling of the output histories. Particular attention is
paid to the largest \(k/\mathcal H\), because the local-expansion
completion contains the gradient contribution
\(-k^2v_{\mathsf M}/(3\mathcal H)\). The regularity conditions
\(\mathcal A\neq0\) and, for \(n<3\), \(\chi\neq0\), are monitored
throughout every integration.

Table~\ref{tab:app_diagnostic_summary} in Appendix~\ref{app:initial_conditions_growth}
collects the definitions and roles
of the growth and response diagnostics, including the distinction between
cross-solver validation and physical departures from the \(n=3\) endpoint.
\section{Results: Covariant Consistency and Scale-Dependent Growth}
\label{sec:results}

\subsection{Background evolution and internal validation}
\label{sec:results-limits}

\begin{figure}[t]
	\centering
	\includegraphics[width=\textwidth]{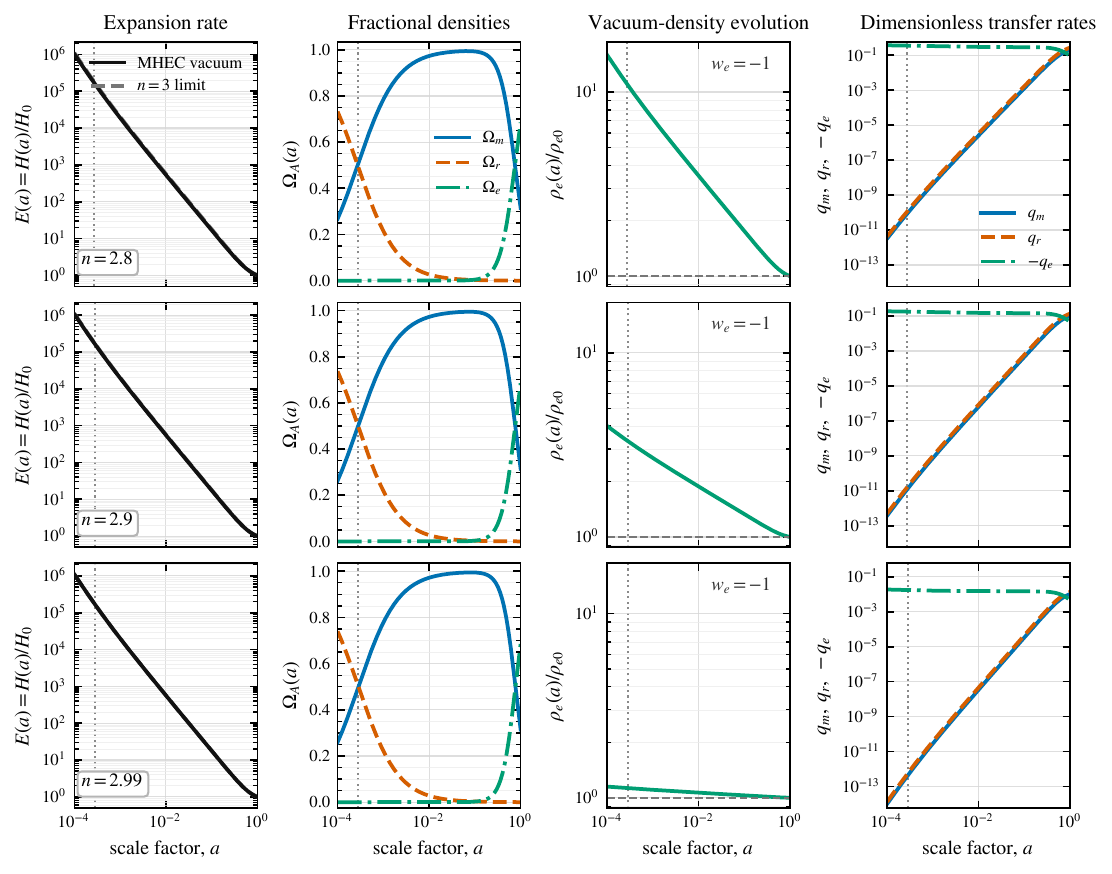}
	\caption{Background evolution of the covariant interacting-vacuum
		MHEC model for \(n=2.8\), \(2.9\), and \(2.99\) (rows).
		The columns show the expansion rate \(E(a)\), including the exact
		\(n=3\) reference; the instantaneous density fractions; the vacuum
		density ratio \(\rho_e(a)/\rho_{e0}=E^{3-n}\); and the dimensionless
		rates \(q_m\), \(q_r\), and \(-q_e\). The vacuum equation of state
		is \(w_e=-1\) throughout. Vertical dotted lines mark
		matter--radiation equality. The parameters are
		\(H_0=67.74\,{\rm km\,s^{-1}\,Mpc^{-1}}\),
		\(\Omega_{m0}=0.315\), and \(\Omega_{r0}=9.0\times10^{-5}\),
		with flatness fixing \(\Omega_{e0}\).}
	\label{fig:background}
\end{figure}

Figure~\ref{fig:background} establishes the background hierarchy used by
the perturbation calculation. Moving away from \(n=3\) increases both
the evolution of the vacuum density and the dimensionless transfer
rates, while the vacuum equation of state remains \(w_e=-1\).
For \(n=2.8\), \(2.9\), and \(2.99\), the maximum relative departures
of \(E(a)\) from the exact \(n=3\) history over
\(10^{-4}\leq a\leq1\) are approximately \(7.7\%\), \(3.7\%\), and
\(0.4\%\), respectively. The equality epochs also approach the exact
endpoint smoothly.

\begingroup
\clubpenalty=10000
For \(n=2\), with radiation omitted, the present completion reduces
to the decaying-vacuum model of
Ref.~\cite{ZimdahlEtAl2011DecayingVacuum}: the material frame coincides
with the matter frame and \(\rho_e=\sigma\Theta_m/3\), where
\(\sigma=\rho_{e0}/H_0\). We recover its background evolution and
comoving perturbation dynamics. For the two illustrative cases
\(\Omega_{m0}=0.3\) and \(0.8\), the present-day ratio
\(R=\delta\rho_e^{\rm com}/\delta\rho_m^{\rm com}\) is small over
\(k=0.01\)--\(0.2\,h\,\mathrm{Mpc}^{-1}\) and decreases in magnitude
toward smaller scales, consistent with Fig.~1 of
Ref.~\cite{ZimdahlEtAl2011DecayingVacuum}, which displays \(R^2\).
At \(k=0.1\,h\,\mathrm{Mpc}^{-1}\) we obtain
\(R^2\simeq2.51\times10^{-11}\) and \(1.78\times10^{-10}\), respectively.
This small vacuum-density contribution does not remove the effect
of energy--momentum transfer on matter growth; the corresponding
present-day logarithmic growth rates are approximately \(-1.05\)
and \(-0.30\).
\par
\endgroup

\subsection{Scale- and parameter-dependent response}
\label{sec:results-signal}

\begin{figure}[t]
	\centering
	\includegraphics[width=\textwidth]{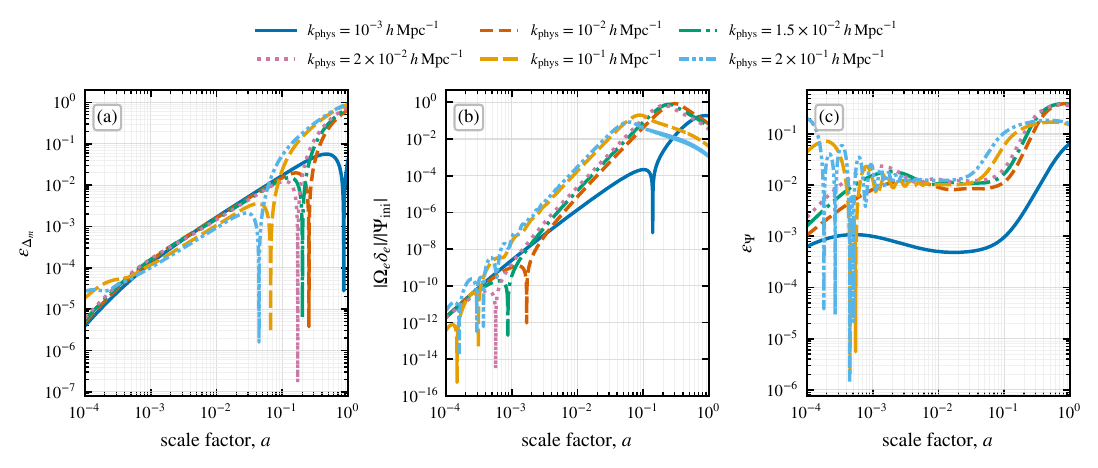}
	\caption{Scale dependent physical response of the selected covariant
		completion at \(n=2.8\), relative to the exact \(n=3\) endpoint.
		Panels (a)--(c) show \(\epsilon_{\Delta_m}\), \(\mathcal V_e\),
		and \(\epsilon_\Psi\), respectively, for the six representative
		comoving wavenumbers. The matter and metric normalizations are
		the fixed endpoint amplitudes over
		\(\mathcal I_a=[10^{-4},1]\), as defined in
		Eq.~\eqref{eq:normalized_response_main}. Curves are unbinned and
		unsmoothed.}
	\label{fig:scale_signal}
\end{figure}

Figure~\ref{fig:scale_signal} shows the physical response of the
selected completion at \(n=2.8\), using the normalized deviations
\(\epsilon_X\) and the vacuum source diagnostic \(\mathcal V_e\) of
Eqs.~\eqref{eq:normalized_response_main} and
\eqref{eq:vacuum_source_main}. The maximum normalized matter response
increases from approximately \(0.06\) to \(0.93\) across the sampled
wavenumbers, while the vacuum source maximum shifts from
\(a\simeq0.9\) to \(a\simeq0.06\). This earlier response at larger
wavenumbers is consistent with the explicit gradient contribution
\(-k^2v_{\mathsf M}/(3\mathcal H)\) to the local expansion perturbation.
The resulting feedback produces a larger accumulated modification of
the matter contrast.

\begin{figure}[t]
	\centering
	\includegraphics[width=\textwidth]{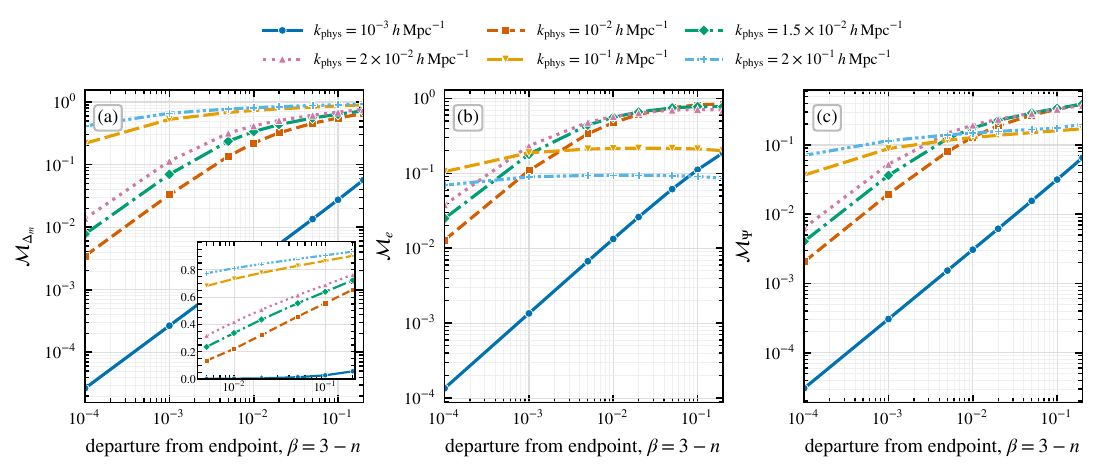}
	\caption{Maximum perturbative response as a function of
		\(\beta=3-n\) for the six representative modes. Panels (a)--(c)
		show \(\mathcal M_{\Delta_m}\), \(\mathcal M_e\), and
		\(\mathcal M_\Psi\), defined in
		Eq.~\eqref{eq:materiality_measures_main} over
		\(\mathcal I_a=[10^{-4},1]\). The eight markers on each curve
		are directly computed solutions for the values of \(n\) in
		Eq.~\eqref{eq:n_scan_values_main}; connecting lines are visual
		guides. The inset in panel (a) shows the six computed points with
		\(5\times10^{-3}\leq\beta\leq2\times10^{-1}\) on a linear
		vertical axis, retaining the logarithmic \(\beta\) coordinate.}
	\label{fig:n_scan_materiality}
\end{figure}

To determine how this response changes toward the endpoint, we define
the three maximum response measures
\begin{equation}
	\mathcal M_{\Delta_m}
	=\max_{a\in\mathcal I_a}\epsilon_{\Delta_m},
	\qquad
	\mathcal M_e
	=\max_{a\in\mathcal I_a}\mathcal V_e,
	\qquad
	\mathcal M_\Psi
	=\max_{a\in\mathcal I_a}\epsilon_\Psi .
	\label{eq:materiality_measures_main}
\end{equation}
Figure~\ref{fig:n_scan_materiality} evaluates them for the eight
values of \(n\) listed in Eq.~\eqref{eq:n_scan_values_main}.
All three measures approach zero as \(n\to3\), although
\(\mathcal M_e\) has a shallow maximum within the sampled range for
the four largest wavenumbers. Their magnitudes at fixed \(\beta\)
remain strongly scale dependent: at \(n=2.9999\),
\(\mathcal M_{\Delta_m}\) ranges from \(2.7\times10^{-5}\) at
\(k_{\rm phys}=10^{-3}\,h\,{\rm Mpc}^{-1}\) to
\(0.41\) at \(0.2\,h\,{\rm Mpc}^{-1}\).
Thus \(\beta\) alone does not determine the perturbative departure;
the wavenumber and diagnostic must also be specified.

\subsection{Late-time comoving growth}
\label{sec:results-growth}

\begin{figure}[t]
	\centering
	\includegraphics[width=\textwidth]{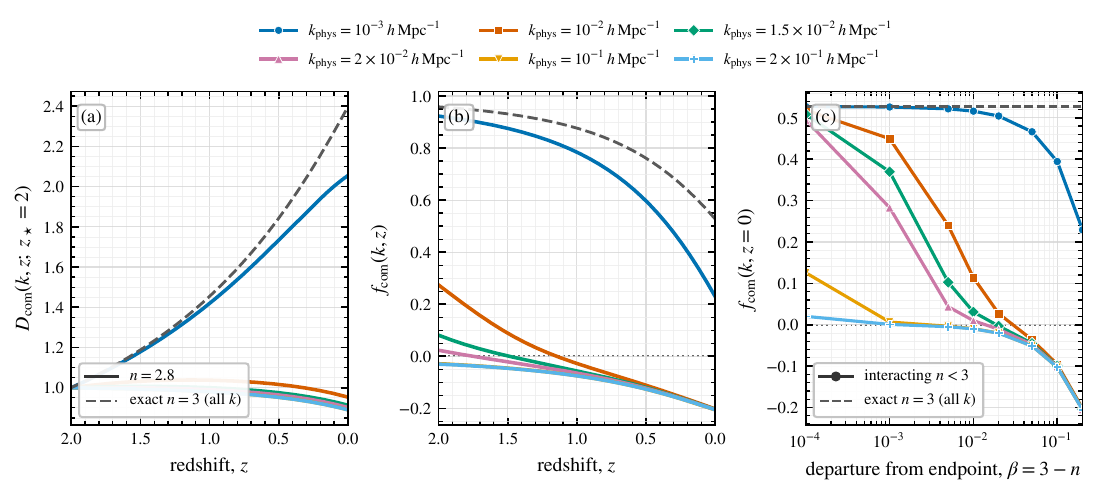}
	\caption{Late time comoving growth. Panel (a) shows
		\(D_{\rm com}(k,z;z_\star=2)\) for \(n=2.8\) and exact
		\(n=3\); panel (b) shows the signed \(f_{\rm com}(k,z)\);
		and panel (c) shows \(f_{\rm com}(k,0)\) at the eight
		interacting scan points as a function of \(\beta=3-n\).
		Colors identify the six comoving wavenumbers. The dashed
		neutral curve and narrow band show the exact \(n=3\) results
		for all modes. The matter contrast remains positive over
		\(0\leq z\leq2\), so negative \(f_{\rm com}\) indicates a
		declining amplitude.}
	\label{fig:comoving_growth}
\end{figure}

Figure~\ref{fig:comoving_growth} shows the late time comoving growth
function \(D_{\rm com}\) and signed logarithmic rate \(f_{\rm com}\)
of Eqs.~\eqref{eq:Dcom_main} and \eqref{eq:fcom_main}. At exact
\(n=3\), the histories of all six modes nearly coincide, reaching
\(D_{\rm com}(k,0;z_\star=2)\simeq2.4\) and
\(f_{\rm com}(k,0)\simeq0.53\), consistent with nearly scale
independent late time growth over the sampled wavenumber range.

For \(n=2.8\), the \(k_{\rm phys}=10^{-3}\,h\,{\rm Mpc}^{-1}\)
mode continues to grow throughout \(0\leq z\leq2\), reaching
\(f_{\rm com}(k,0)\simeq0.23\). The three intermediate wavenumbers turn
over at \(z\simeq1.15\)--\(1.75\) and subsequently decline, reaching
\(f_{\rm com}(k,0)\simeq-0.2\); the two largest wavenumbers decline
throughout \(0\leq z\leq2\). Since \(\Delta_m\) remains
positive, these negative rates describe a genuine decrease of the
comoving matter contrast. The growth rates and turnover locations are
stable under tighter integration tolerances and reduced output sampling.

Panel~(c) places this benchmark in the parameter scan. For each sampled
wavenumber, \(f_{\rm com}(k,0)\) moves monotonically toward the
positive exact \(n=3\) value as \(\beta\) decreases. The late time
decline is therefore a scale dependent effect of the stronger
interaction regime that recedes toward the endpoint.

Table~\ref{tab:growth_index} summarizes the scale and parameter
dependence of the present-day growth index. At exact \(n=3\),
the index is nearly scale independent,
\(\gamma_g\simeq0.554\). For the interacting solutions with
positive growth, larger indices indicate stronger suppression
relative to this reference, since the present matter fraction
is held fixed. Even at the closest interacting point in the
scan, \(n=2.9999\), the indices range from approximately
\(0.554\) to \(3.376\) across the sampled modes. Thus, proximity
to the endpoint in \(n\) does not imply small departures on
every sampled scale, and a single scale-independent growth
index cannot generally describe the interacting regime.

As \(f_{\rm com}\to0^+\), the index tends to \(+\infty\),
reflecting an increasingly small positive growth rate.
For \(f_{\rm com}\leq0\), no finite real index exists.
The signed growth rate therefore remains necessary to
describe the transition from growth to decline.

\begin{table}[htbp]
	\centering
	\caption{Present-day growth index \(\gamma_g(k,0)\) for the scan in
		Eq.~\eqref{eq:n_scan_values_main} and the exact \(n=3\) reference,
		with \(\Omega_{m0}=0.315\). Column headings give
		\(k_{\rm phys}\) in \(h\,\mathrm{Mpc}^{-1}\). A dash denotes
		\(f_{\rm com}(k,0)\leq0\).}
	\label{tab:growth_index}
	\begin{tabular}{@{}l*{6}{@{\hspace{1.2em}}r}@{}}
		\toprule
		\(n\)  & \(0.001\) & \(0.01\) & \(0.015\) & \(0.02\) & \(0.1\) & \(0.2\) \\
		\midrule
		2.8    & 1.275     & ---      & ---       & ---      & ---     & ---     \\
		2.9    & 0.805     & ---      & ---       & ---      & ---     & ---     \\
		2.95   & 0.661     & ---      & ---       & ---      & ---     & ---     \\
		2.98   & 0.593     & 3.130    & ---       & ---      & ---     & ---     \\
		2.99   & 0.573     & 1.881    & 3.014     & 3.999    & ---     & ---     \\
		2.995  & 0.563     & 1.236    & 1.971     & 2.714    & ---     & ---     \\
		2.999  & 0.556     & 0.692    & 0.862     & 1.093    & 4.356   & 6.196   \\
		2.9999 & 0.554     & 0.568    & 0.585     & 0.609    & 1.796   & 3.376   \\
		3      & 0.55420   & 0.55437  & 0.55437   & 0.55437  & 0.55437 & 0.55437 \\
		\bottomrule
	\end{tabular}
\end{table}
\FloatBarrier

\section{Physical Interpretation and Scope}
\label{sec:discussion}

The predictions obtained here apply to the specified macroscopic
completion of MHEC. The homogeneous density law alone does not fix
the perturbation dynamics: other local vacuum relations or current
splits could reproduce the same background while yielding different
perturbative predictions.

The local expansion relation makes the vacuum response sensitive
to gradients of the material velocity, providing a direct source
of scale dependence. In the stronger interaction regime, this
dependence affects the qualitative behavior of matter perturbations,
allowing growth to turn into decline. The sign of \(f_{\rm com}\)
is unchanged by a common rescaling of the fixed adiabatic initial
state, so this distinction is independent of its overall normalization.

The growth turnovers persist under numerical refinement, supporting
their interpretation as a dynamical feature of the tested solutions.
This numerical robustness does not constitute a general proof of
perturbative stability.

The endpoint scan shows that the size of the perturbative departure
depends on both proximity to \(n=3\) and wavenumber. The approximately
linear approach found for the dedicated sequence applies at its
fixed wavenumber and does not establish a universal scaling over
the full parameter and wavenumber range.

The matter and radiation sectors considered here are effective fluids.
Here \emph{effective} has different meanings for the material and entropic
sectors. Matter and radiation are assumed macroscopic perfect fluids
with local pressures \(p_m=0\) and \(p_r=\rho_rc^2/3\), whose currents
describe energy and momentum exchange. The calculation does not resolve
cold dark matter, baryons, photons, and neutrinos or their microscopic
interactions. Species-specific dynamics and interactions are needed for
CMB predictions \cite{MaBertschinger1995,ZhangLeeGeng2019RVM}.
For \(\rho_e\), the term instead denotes the representation of the
entropic contribution in Einstein form, with vacuum pressure
\(p_e=-\rho_ec^2\), distinct from the horizon thermodynamic pressure
in Eq.~\eqref{eq:pe_rhoe}. The material densities are not analogous
redefinitions of this contribution. Rewriting their background balance
equations using effective dilution parameters does not change the
local pressure laws or prescribe new perturbative sound speeds.

A quantitative comparison with observations requires a treatment of
cold dark matter, baryons, photons, and neutrinos with specified species
currents and primordial initial conditions. Their transfer functions
and the primordial normalization would determine the matter power
spectrum and \(\sigma_8(z)\), the root-mean-square matter fluctuation
smoothed over a comoving radius of \(8h^{-1}\,\mathrm{Mpc}\).
This quantity depends on an integral over wavenumber, so a growth factor
at one wavenumber is insufficient when growth is scale dependent.
Moreover, the transfer terms in the matter continuity
equation modify the relation between density evolution and velocity.
Redshift space predictions therefore require a consistent calculation
of both fields. We therefore report the mode-dependent \(\gamma_g\)
without assigning an observational \(f\sigma_8\) to the present
single-mode growth histories.

A natural extension of the enthalpy weighting to individual
relativistic species would give photons the same fractional transfer,
\(q_\gamma\equiv\bar Q_\gamma/(H\rho_\gamma)=q_r
=2(3-n)\Omega_e\). This is an additional species-level assumption.
If the photon spectrum also remains Planckian,
\(\rho_\gamma\propto T_\gamma^4\) implies
\begin{equation}
	\begin{aligned}
		\frac{d\ln T_\gamma}{d\ln a} & =-1+\frac{q_r}{4},                        \\
		\frac{T_\gamma(z)}{T_{\gamma0}(1+z)}
		                             & =\exp\!\left[-\frac14\int_0^z
			                                      \frac{q_r(z')}{1+z'}\,dz'\right].
	\end{aligned}
	\label{eq:conditional_photon_temperature}
\end{equation}
The standard law is recovered at \(n=3\). For our \(n=2.8\)
benchmark, this ratio is \(0.9619\) at \(z=2\), or \(3.81\%\)
below the standard value at the same present temperature.
Positive energy injection slows cooling and therefore gives a lower
past temperature when today's temperature is held fixed.

Preservation of a Planck spectrum does not follow from
\(p_r=\rho_rc^2/3\) or the radiation energy balance. It requires
compatible photon production and energy transfer, together with an
appropriate frequency dependence; the number and energy balances
alone are insufficient \cite{Chluba2014Temperature}.
Our fluid equations do not specify this process and thus do not
predict whether the spectrum remains Planckian or the amplitudes
of possible distortions.

\section{Conclusions}
\label{sec:conclusions}

We have constructed an explicit covariant macroscopic completion of
interacting MHEC and derived its closed linear scalar perturbation
system. The local dependence of the vacuum density on the material
energy frame expansion, together with the enthalpy weighted division of
the compensating current, determines the vacuum perturbation and the
energy and momentum transfer. This provides a definite perturbative
theory for the chosen constitutive prescriptions, with no independent
vacuum velocity or sound speed prescription.

The numerical solutions recover the exact \(n=3\) endpoint and agree
there with an independent \(\Lambda\)CDM implementation. The
dedicated sequence at \(k_{\rm phys}=0.01\,h\,{\rm Mpc}^{-1}\)
approaches this endpoint consistently with a leading linear dependence
on \(\beta=3-n\). Away from it, the main dynamical result is strong
scale dependence: at \(n=2.8\), five of the six modes shown in
Fig.~\ref{fig:comoving_growth} have declining positive comoving matter
contrasts at late times, while
the longest sampled mode continues to grow. The scan recovers positive
growth rates toward the endpoint, but the magnitude of the
perturbative departure at fixed \(\beta\) remains strongly dependent
on wavenumber.

These results establish the response of the specified effective theory
within the tested domain. The consistency and convergence tests support
the numerical regularity of the sampled solutions, while observational
predictions require an extension to individual species with specified
currents and primordial initial conditions.

\appendix
\section{Explicit reduction and constraint preservation}
\label{app:implementation}
\label{app:perturbation_variables}
\label{app:wavenumber_convention}
\label{app:vacuum_transfer_constraints}

We set \(c=1\), except in the wavenumber conversion below; the densities
then have the same units as the pressures. Restoring \(c\) gives the
mass-equivalent densities used in Sec.~\ref{sec:background}.
Let \(\eta_{\rm phys}\) and \(X^i\) denote dimensionful conformal
time and comoving coordinates in the Newtonian-gauge metric.
For the material components \(A\in\{m,r\}\), the velocity convention is
\begin{equation}
	u_{Ai}=a\,\partial_iV_A,
	\qquad
	\widehat\eta=H_0\eta_{\rm phys},
	\qquad
	v_A=H_0V_A.
	\label{eq:app_dimensionless_time_velocity}
\end{equation}
A prime denotes \(\mathrm d/\mathrm d\widehat\eta\), so that
\(\rho_A'=\mathcal H\rho_{A,x}\) and
\(\mathrm d\bar\rho_A/\mathrm d\eta_{\rm phys}=H_0\bar\rho_A'\),
where \(x=\ln a\) and \(\mathcal H=aE\).
We write \(\delta_A=\delta\rho_A/\bar\rho_A\) for all three components.

The Fourier convention is
\(\exp(i\boldsymbol k_{\rm com}\cdot\boldsymbol X)\).
Numerical results use the label \(k_{\rm phys}\equiv k_{\rm com}\)
for the dimensional comoving wavenumber in \(h\,{\rm Mpc}^{-1}\),
with \(h=H_0/(100\,{\rm km\,s^{-1}\,Mpc^{-1}})\).
The dimensionless mode parameter and horizon-scale ratio are
\begin{equation}
	k=\frac{c\,k_{\rm phys}}{H_0},
	\qquad
	\frac{k}{\mathcal H}=\frac{c\,k_{\rm phys}}{aH}.
	\label{eq:app_dimensionless_wavenumber}
\end{equation}
The factors of \(h\) cancel in this conversion.

For a nonzero background transfer rate, the current components are
\begin{equation}
	Q_A^0=\frac{\bar Q_A(1-\Psi)+\delta\bar Q_A}{a},
	\qquad
	Q_{Ai}=a\bar Q_A\partial_iV_{Q_A},
	\label{eq:app_current_components}
\end{equation}
with \(v_{Q_A}=H_0V_{Q_A}\) and
\(\mathcal R_A=\delta\bar Q_A/\bar Q_A\).
The potentials \(v_{Q_A}\) specify current directions.
The direct continuity source is
\(S_A^{(Q)}=q_A(\mathcal R_A-\delta_A+\Psi)\).
For the prescribed split it becomes \(q_A\mathcal S_{\mathsf M}\),
with \(\mathcal S_{\mathsf M}\) defined in
Eq.~\eqref{eq:common_material_source_main} and the splitting weights
evaluated on the background.

Spatial conservation for either material component gives
\begin{equation}
	\begin{split}
		 & \frac{\mathrm d}{\mathrm d\eta_{\rm phys}}
		\left[(\bar\rho_A+\bar p_A)V_A\right]
		+4\mathcal H_{\rm phys}(\bar\rho_A+\bar p_A)V_A
		\\
		 & \hspace{1em}
		+(\bar\rho_A+\bar p_A)\Psi+\delta p_A
		=a\bar Q_A V_{Q_A}.
	\end{split}
	\label{eq:app_spatial_conservation}
\end{equation}
Using the background balance, constant \(w_A=\bar p_A/\bar\rho_A\),
and \(\delta p_A=w_A\delta\rho_A\), this becomes
\begin{equation}
	\begin{split}
		v_{A,x}={} & -(1-3w_A)v_A
		-\frac{1}{\mathcal H}
		\left(\Psi+\frac{w_A}{1+w_A}\delta_A\right)
		\\
		           & +q_A\left(\frac{v_{Q_A}}{1+w_A}-v_A\right).
	\end{split}
	\label{eq:app_general_material_euler}
\end{equation}
For radiation, the factor \(3/4\) therefore multiplies the current
potential, while the drag term is \(-q_rv_r\); its coefficient includes
the background evolution of the radiation enthalpy
\cite{MalikWands2005}.

\subsection{Explicit vacuum derivative}
\label{app:first_order_system}

Differentiating the algebraic reconstruction in
Eq.~\eqref{eq:deltae_algebraic_main} appears implicit because the
material density derivatives contain \(\delta_{e,x}\).
The following reduction removes this dependence while retaining an
explicit expression for every auxiliary derivative.
Define
\begin{equation}
	g_k=\frac{k^2}{3\mathcal H^2},
	\qquad
	\ell_k=\frac{k^2}{3\mathcal H}.
	\label{eq:app_auxiliary_factors}
\end{equation}
The required background derivatives are
\begin{align}
	\Omega_{m,x} & =\Omega_m(-3+q_m-2\chi),
	             & \Omega_{r,x}             & =\Omega_r(-4+q_r-2\chi),\nonumber  \\
	\Omega_{e,x} & =\Omega_e(q_e-2\chi),
	             & \mathcal W_x             & =\Omega_{m,x}+\frac43\Omega_{r,x}.
	\label{eq:app_omega_derivatives}
\end{align}
Differentiating the material-frame velocity gives
\begin{equation}
	\begin{split}
		v_{\mathsf M,x}={} & \frac{1}{\mathcal W}
		\left[\Omega_{m,x}v_m+\Omega_mv_{m,x}
			+\frac43(\Omega_{r,x}v_r+\Omega_rv_{r,x})\right]
		\\
		                   & -\frac{\mathcal W_x}{\mathcal W}v_{\mathsf M},
	\end{split}
	\label{eq:app_vM_x_explicit}
\end{equation}
where the material velocity derivatives follow from
Eq.~\eqref{eq:app_general_material_euler} with
\(w_m=0\) and \(w_r=1/3\).

Separate the direct continuity sources by defining
\begin{equation}
	\delta_{m,x}^{(0)}=\frac{k^2}{\mathcal H}v_m+3\Psi_x,
	\qquad
	\delta_{r,x}^{(0)}=\frac43
	\left(\frac{k^2}{\mathcal H}v_r+3\Psi_x\right).
	\label{eq:app_free_density_derivatives}
\end{equation}
Only the direct transfer terms are omitted here; the background and
velocity equations retain their full interacting values.
The corresponding derivative of the numerator \(\mathcal N\) is
\begin{equation}
	\begin{split}
		\mathcal N_x^{(0)}={} & \frac12
		\left[\Omega_{m,x}\delta_m+\Omega_m\delta_{m,x}^{(0)}
			+\Omega_{r,x}\delta_r+\Omega_r\delta_{r,x}^{(0)}\right]
		\\
		                      & -2(1+\chi)g_k\Psi+g_k\Psi_x
		+(1+\chi)\ell_kv_{\mathsf M}-\ell_kv_{\mathsf M,x}.
	\end{split}
	\label{eq:app_N_x_free}
\end{equation}
With \(\mathcal A_x=-\beta\Omega_{e,x}/2\), define
\begin{equation}
	\mathcal F_e=\mathcal N_x^{(0)}-\mathcal D\mathcal A_x
	-\frac12\Omega_eq_e(\delta_e-\delta_\xi).
	\label{eq:app_Fe_explicit}
\end{equation}
Reinserting the continuity sources and using total transfer
conservation, Eq.~\eqref{eq:q_weighted_conservation_main}, gives
\begin{equation}
	\mathcal N_x=\mathcal N_x^{(0)}
	-\frac12\Omega_eq_e(\delta_e-\delta_\xi)
	-\frac12\Omega_e\delta_{e,x}.
	\label{eq:app_N_x_transfer}
\end{equation}
Differentiation of \(\delta_e=\beta\mathcal N/\mathcal A\) then yields
\begin{equation}
	\mathcal A\delta_{e,x}
	=\beta\left(\mathcal F_e-\frac12\Omega_e\delta_{e,x}\right).
	\label{eq:app_deltae_x_intermediate}
\end{equation}
Since \(\mathcal A+\beta\Omega_e/2=1\), the explicit result is
\begin{equation}
	\delta_{e,x}=\beta\mathcal F_e,
	\qquad
	\frac{\delta_{e,x}}{q_e}=\frac{\mathcal F_e}{\chi}
	\quad(\beta\chi\neq0).
	\label{eq:app_deltae_x_explicit}
\end{equation}
Consequently, for nonzero background currents,
\begin{equation}
	\mathcal S_{\mathsf M}
	=\delta_e+\frac{\mathcal F_e}{\chi}-\delta_\xi.
	\label{eq:app_common_material_source_explicit}
\end{equation}
Inserting this source into
Eqs.~\eqref{eq:radiation_continuity_main}--\eqref{eq:closed_local_expansion_system_main}
completes the explicit five-variable system.

The representation requires \(\mathcal A\neq0\) and, for interacting
solutions, \(\chi\neq0\). On the stated branch, positive material
densities imply \(\chi<0\), and the bound following
Eq.~\eqref{eq:deltae_algebraic_main} ensures \(\mathcal A>0\).
At exact \(n=3\), all complete interaction terms vanish and
\(\delta_e=\delta_{e,x}=0\); the ratios defining \(v_Q\),
\(\mathcal R_A\), and \(\delta_{e,x}/q_e\) are not evaluated.
The finite auxiliary continuation \(\mathcal F_e/\chi\) does not
assign a value to the last ratio at the endpoint.
The smooth zero-interaction limit is taken at fixed finite \(k\)
on a finite evolution interval within this regular domain.

\subsection{Constraint preservation}
\label{app:background_variables}
\label{app:einstein_constraint_propagation}

For the background, differentiating Eq.~\eqref{eq:Omegae_tilde}
with the evolution equations and amplitudes of Sec.~\ref{sec:background}
gives
\begin{equation}
	\widetilde\Omega_{e,x}
	=-\widetilde A_mE^{1-n}\widetilde\Omega_m
	-\widetilde A_rE^{1-n}\widetilde\Omega_r.
	\label{eq:app_entropic_derivative}
\end{equation}
These terms cancel the material transfers in the derivative of the
Friedmann residual defined in Eq.~\eqref{eq:Friedmann_residual_validation},
so \(\mathcal C_{F,x}=0\). Initial data on the Friedmann constraint
surface therefore remain on it.

For scalar perturbations, introduce the normalized total isotropic pressure
perturbation and material momentum potential,
\begin{equation}
	\Pi=\frac13\Omega_r\delta_r-\Omega_e\delta_e,
	\qquad
	U=\Omega_mv_m+\frac43\Omega_rv_r=\mathcal Wv_{\mathsf M}.
	\label{eq:app_total_pressure_momentum}
\end{equation}
Summing the conservation equations gives
\begin{align}
	\delta_{{\rm tot},x}
	    & =-(3+2\chi)\delta_{\rm tot}-3\Pi
	+3\mathcal W\Psi_x+\frac{k^2}{\mathcal H}U,
	\label{eq:app_total_energy_conservation}                  \\
	U_x & =-(4+2\chi)U-\frac{\mathcal W\Psi+\Pi}{\mathcal H}.
	\label{eq:app_total_momentum_conservation}
\end{align}
For nonzero background currents, the momentum-transfer terms combine as
\begin{equation}
	(\Omega_mq_m+\Omega_rq_r)v_Q
	=-\Omega_eq_ev_Q=\frac{\Omega_e\delta_e}{\mathcal H},
	\label{eq:app_momentum_transfer_cancellation}
\end{equation}
which supplies the vacuum-pressure contribution. At exact \(n=3\),
both the transfer terms and \(\delta_e\) vanish.

Using the \(00\) equation, the momentum residual defined in
Eq.~\eqref{eq:momentum_residual_validation} becomes
\begin{equation}
	\mathcal C_{0i}=-g_k\Psi-\frac12\delta_{\rm tot}
	+\frac32\mathcal H U.
	\label{eq:app_momentum_residual}
\end{equation}
Differentiating this expression with
\(\mathcal H_x=(1+\chi)\mathcal H\), \(\chi=-3\mathcal W/2\),
and the total conservation equations yields
\begin{equation}
	\mathcal C_{0i,x}=-(3+\chi+g_k)\mathcal C_{0i}.
	\label{eq:app_momentum_constraint_propagation}
\end{equation}
Thus the initial constraint imposed in
Appendix~\ref{app:initial_conditions_growth} propagates homogeneously
in the exact differential system.

Differentiating the \(00\) equation and using total energy conservation
also gives the trace spatial Einstein residual,
\begin{equation}
	\begin{split}
		\mathcal E_{\rm tr}
		 & \equiv\Psi_{xx}+(4+\chi)\Psi_x+(3+2\chi)\Psi-\frac32\Pi
		\\
		 & =-g_k\mathcal C_{0i}.
	\end{split}
	\label{eq:app_trace_einstein_residual}
\end{equation}
It vanishes on the propagated constraint surface, so no additional
independent Einstein evolution equation is required.

\section{Initial conditions, normalization, and reported diagnostics}
\label{app:initial_conditions_growth}

This appendix specifies the initial data and the numerical settings
used for all six wavenumbers, and gives the analytic growth derivative used
in the reported diagnostics.
We use the evolution system of Sec.~\ref{sec:perturbations}, with
the explicit reduction and conventions of Appendix~\ref{app:implementation}.

\subsection{Background and super-horizon initialization}
\label{app:adiabatic_ic}

The background is initialized at the present epoch and integrated
backward from
\begin{equation}
	E(0)=1,
	\qquad
	\widetilde\Omega_m(0)=\Omega_{m0},
	\qquad
	\widetilde\Omega_r(0)=\Omega_{r0},
\end{equation}
using the fiducial cosmology specified in Sec.~\ref{sec:numerics}.
For all six wavenumbers, the perturbations start at
\begin{equation}
	x_{\rm ini}=-17,\qquad
	a_{\rm ini}=\exp(-17),\qquad
	\Psi_{\rm ini}=-10^{-5},\qquad
	\frac{k}{\mathcal H_{\rm ini}}\leq10^{-2}.
	\label{eq:app_numerical_initial_settings}
\end{equation}
The super-horizon condition is checked separately for every mode.

The material initial data satisfy the first equality in
Eq.~\eqref{eq:adiabatic_interacting_main}.
At leading super-horizon order we use
\begin{equation}
	\delta_r(x_{\rm ini})=-2\Psi_{\rm ini},
	\qquad
	\delta_m(x_{\rm ini})
	=
	\frac{3-q_m(x_{\rm ini})}{4-q_r(x_{\rm ini})}
	\delta_r(x_{\rm ini}).
	\label{eq:app_ic_delta_rm}
\end{equation}
The interacting vacuum supplies no additional initial datum: its
contrast is reconstructed from Eq.~\eqref{eq:deltae_algebraic_main}.

With the leading super-horizon density data above, we fix the common
initial material velocity by imposing the Einstein momentum constraint
at the finite initial time.
Let \(g_{\rm ini}\) and \(\ell_{\rm ini}\) denote the initial values
of the factors in Eq.~\eqref{eq:app_auxiliary_factors}, and let
\(\mathcal A_{\rm ini}\) be the initial value of \(\mathcal A\)
defined in Eq.~\eqref{eq:A_N_main}. Define
\begin{equation}
	\mathcal N_{0,\rm ini}
	=
	\frac12
	\left(\Omega_m\delta_m+\Omega_r\delta_r\right)_{\rm ini}
	+g_{\rm ini}\Psi_{\rm ini}.
\end{equation}
Then
\begin{equation}
	v_m(x_{\rm ini})=v_r(x_{\rm ini})\equiv v_{\rm ini}
	=
	\frac{\mathcal N_{0,\rm ini}}
	{\frac32\mathcal A_{\rm ini}\mathcal H_{\rm ini}\mathcal W_{\rm ini}
		+\frac12\beta\Omega_{e,\rm ini}\ell_{\rm ini}}
	\label{eq:app_exact_initial_velocity}
\end{equation}
solves \(\mathcal C_{0i}(x_{\rm ini})=0\) after the algebraic
reconstruction of \(\delta_e\), completing the initial state in
Eq.~\eqref{eq:state_vector_main}.

For \(n<3\), the reconstructed vacuum also satisfies
Eq.~\eqref{eq:adiabatic_interacting_main} to leading order in
\(k/\mathcal H_{\rm ini}\). At \(n=3\), the vacuum contrast and all
currents vanish exactly; no ratio by \(q_e=0\) is formed.

\subsection{Comoving matter contrast and signed growth}
\label{app:growth_rate_diagnostics}

The comoving contrast, normalized growth function, and signed growth
rate are defined in Eqs.~\eqref{eq:comoving_matter_main},
\eqref{eq:Dcom_main}, and \eqref{eq:fcom_main}. We evaluate
\(\Delta_{m,x}\) from the same analytic right-hand sides as the evolution.  Since
\begin{equation}
	q_{m,x}=(1-n)\chi q_m,
	\qquad
	\mathcal H_x=(1+\chi)\mathcal H,
\end{equation}
differentiating Eq.~\eqref{eq:comoving_matter_main} gives
\begin{equation}
	\begin{split}
		\Delta_{m,x}
		={} & \delta_{m,x}
		-\mathcal H
		\left[(3-q_m)(1+\chi)-q_{m,x}\right]v_m
		\\
		    & -(3-q_m)\mathcal H v_{m,x}.
	\end{split}
	\label{eq:app_delta_m_comoving_x}
\end{equation}
A high order grid derivative of \(\Delta_m\) is used only as a numerical
cross-check.  The implementation also rejects any evaluation window in
which \(\Delta_m\) approaches or crosses zero.

\subsection{Diagnostic summary}
\label{app:response_diagnostics}

\begin{figure}[t]
	\centering
	\includegraphics[width=\textwidth]{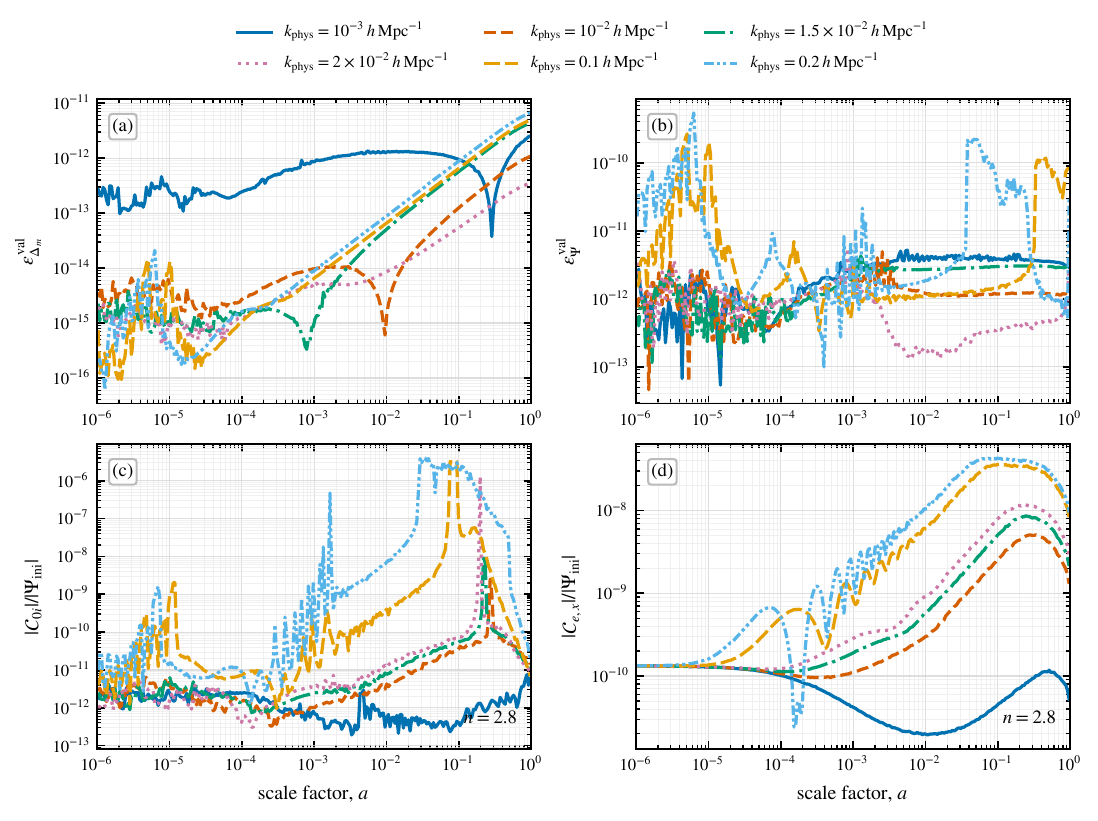}
	\caption{Covariant consistency and exact endpoint validation for
		\(k_{\rm phys}=10^{-3},\,10^{-2},\,1.5\times10^{-2},\,
		2\times10^{-2},\,0.1,\,0.2\;h\,{\rm Mpc}^{-1}\).
		Panels (a) and (b) show the normalized validation differences
		\(\epsilon_{\Delta_m}^{\rm val}\) and \(\epsilon_\Psi^{\rm val}\)
		of Eq.~\eqref{eq:validation_difference_main} between the main solver
		at exact \(n=3\) and an independent \(\Lambda\)CDM solver.
		Panels (c) and (d) show, for \(n=2.8\), the Einstein momentum
		residual and the residual of the explicit \(\delta_{e,x}\)
		equation relative to a five point directional derivative of the
		algebraic constitutive law. Residual curves are displayed as
		conservative maxima in narrow logarithmic bins of \(a\); quoted
		bounds use the original unbinned arrays.}
	\label{fig:covariant_consistency}
\end{figure}

\begin{figure}[t]
	\centering
	\includegraphics[width=\textwidth]{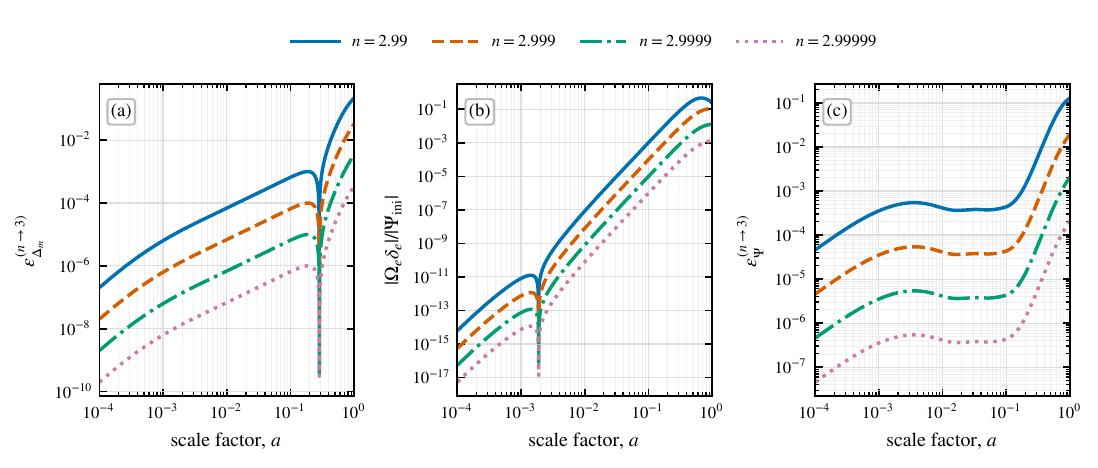}
	\caption{Continuous approach to the exact \(n=3\) endpoint at
		\(k_{\rm phys}=0.01\,h\,{\rm Mpc}^{-1}\) for
		\(n=2.99\), \(2.999\), \(2.9999\), and \(2.99999\).
		Panels (a)--(c) show \(\epsilon_{\Delta_m}\), \(\mathcal V_e\),
		and \(\epsilon_\Psi\), defined in
		Eqs.~\eqref{eq:normalized_response_main} and
		\eqref{eq:vacuum_source_main}. The reference normalizations are
		constant over \(\mathcal I_a=[10^{-4},1]\). Curves are unbinned
		and unsmoothed; sharp minima are zero crossings of the
		corresponding differences or source.}
	\label{fig:n3_limit}
\end{figure}

For \(X\in\{\Delta_m,\Psi\}\), the validation differences displayed in
the upper panels of Fig.~\ref{fig:covariant_consistency} are defined by
\begin{equation}
	\epsilon_X^{\rm val}(k,a)
	=
	\frac{
		\left|X_{\rm main}(k,a;3)
		-X_{\Lambda{\rm CDM}}^{\rm ind}(k,a)\right|
	}{
		\displaystyle\max_{a'\in\mathcal I_{\rm val}}
		\left|X_{\Lambda{\rm CDM}}^{\rm ind}(k,a')\right|
	},
	\qquad
	\mathcal I_{\rm val}=[10^{-6},1].
	\label{eq:validation_difference_main}
\end{equation}
The validation interval extends to \(a=10^{-6}\) to test
the agreement between the two solvers during the early
radiation era. The physical-response diagnostics instead
use the common interval \(10^{-4}\leq a\leq1\) adopted
for Figs.~\ref{fig:scale_signal}, \ref{fig:n_scan_materiality}, and \ref{fig:n3_limit}.
These intervals specify the diagnostic windows and their
reference normalizations; all six modes are integrated from
\(a_{\rm ini}=e^{-17}\).

To monitor the \(00\) constraint in the reference solver, we define
\begin{equation}
	\mathcal C_{00}^{\rm ref}
	=\Psi_{x,0i}^{\rm ref}-\Psi_{x,00}^{\rm ref},
	\label{eq:reference_00_residual_validation}
\end{equation}
where the two derivatives are evaluated from
Eqs.~\eqref{eq:einstein_momentum_constraint_main} and
\eqref{eq:psi_x_main} at \(n=3\).
Its reported residual is
\(\max|\mathcal C_{00}^{\rm ref}|/|\Psi_{\rm ini}|\) over
\(\mathcal I_{\rm val}\).

The background integration is monitored through
\begin{equation}
	\mathcal C_F
	=
	E^2-\tilde\Omega_m-\tilde\Omega_r-\tilde\Omega_e.
	\label{eq:Friedmann_residual_validation}
\end{equation}
The reported background error is the maximum of
\(|\mathcal C_F|/E^2\) over the background integration interval.
For the perturbations we monitor the local constitutive residual
\begin{equation}
	\mathcal C_e
	=
	\delta_e
	-
	\beta
	\left[
		-(\Psi+\Psi_x)
		-\frac{k^2}{3\mathcal H}v_{\mathsf M}
		\right],
	\label{eq:local_expansion_residual_validation}
\end{equation}
the momentum-constraint residual
\begin{equation}
	\mathcal C_{0i}
	=
	\Psi_x+\Psi
	+\frac32\mathcal H\mathcal Wv_{\mathsf M},
	\label{eq:momentum_residual_validation}
\end{equation}
and the transfer-identity residual, with
\(\mathcal R_A\equiv\delta\bar Q_A/\bar Q_A\),
\begin{equation}
	\mathcal C_Q
	=
	\mathcal R_e-\xi_m\mathcal R_m-\xi_r\mathcal R_r,
	\label{eq:current_conservation_residual_validation}
\end{equation}
as well as an independent derivative residual for the algebraically
reconstructed vacuum perturbation,
\begin{equation}
	\mathcal C_{e,x}
	=
	\delta_{e,x}^{\rm(explicit)}
	-
	\frac{\dd}{\dd x}
	\left(\beta\frac{\mathcal N}{\mathcal A}\right).
	\label{eq:gradient_residuals_validation}
\end{equation}
The second term in Eq.~\eqref{eq:gradient_residuals_validation} is
evaluated numerically as a five-point directional derivative of the
algebraic map along the local five-variable right-hand side. The algebraic identities \(\mathcal C_e\) and \(\mathcal C_Q\)
check the implementation of the constitutive law and transfer split;
\(\mathcal C_{0i}\) and \(\mathcal C_{e,x}\) independently test constraint
propagation and the differentiated reduction. These residuals are
monitored along the solution and are not additional evolution equations.

The maximum normalized Friedmann residual,
\(\max_x[|\mathcal C_F|/E^2]\), defined in
Eq.~\eqref{eq:Friedmann_residual_validation}, remains below
\(2.7\times10^{-11}\). The exact \(n=3\) background agrees with
Eq.~\eqref{eq:n3_background_exact} to better than \(1.0\times10^{-10}\).

Figure~\ref{fig:covariant_consistency} validates the perturbation
calculation. At exact $n=3$, the normalized differences between
the main solver and the independent $\Lambda$CDM implementation
remain below $10^{-10}$ for $\Delta_m$ and $5.5\times10^{-10}$ for $\Psi$ throughout
the validation interval. The normalized independent $00$ constraint
residual defined in Eq.~\eqref{eq:reference_00_residual_validation}
also remains below $10^{-10}$.

For the interacting branch, the lower panels show the Einstein
momentum residual and the independent derivative test of the
algebraic vacuum relation at $n=2.8$. Across the full parameter
and wavenumber scan, these normalized residuals remain below
$4.4\times10^{-6}$ and $4.4\times10^{-8}$, respectively. These small residuals support the consistency of the numerical
evolution with the momentum constraint and the differentiated
vacuum relation. Physical departures from the exact $n=3$
solution are quantified separately in Fig.~\ref{fig:scale_signal}.
The homogeneous propagation law for the momentum constraint
is derived in Eq.~\eqref{eq:app_momentum_constraint_propagation}.
All sampled solutions remain finite, and the denominator
$\mathcal A$ in Eq.~\eqref{eq:deltae_algebraic_main} stays bounded
away from zero, keeping the algebraic reconstruction regular.

Having validated the endpoint, we next test whether the interacting
branch approaches it continuously. Figure~\ref{fig:n3_limit} uses
\(k_{\rm phys}=0.01\,h\,{\rm Mpc}^{-1}\) and
\(\beta=3-n=10^{-2},10^{-3},10^{-4},10^{-5}\). Toward the endpoint,
reducing \(\beta\) by a factor of ten reduces the maximum normalized
matter and metric deviations, and the maximum gravitationally weighted
vacuum source, by approximately the same factor. This supports a regular, approximately first order
approach to \(n=3\) for the tested mode and parameter sequence.

Table~\ref{tab:app_diagnostic_summary} collects the definitions and roles
of the reported diagnostics.

\begin{table}[t]
	\centering
	\caption{Definitions and roles of the reported perturbation diagnostics.}
	\label{tab:app_diagnostic_summary}
	\begin{tabular}{@{}l@{\hspace{1em}}l@{\hspace{1em}}l@{}}
		\toprule
		Quantity                                                  & Definition                          & Role                               \\
		\midrule
		\(\Delta_m\)                                              & Eq.~\eqref{eq:comoving_matter_main} & comoving matter density contrast   \\
		\(D_{\rm com}\)                                           & Eq.~\eqref{eq:Dcom_main}            & growth normalized at \(z_\star=2\) \\
		\(f_{\rm com}\)                                           & Eq.~\eqref{eq:fcom_main}            & signed logarithmic growth rate     \\
		\(\gamma_g\)                                              & Eq.~\eqref{eq:growth_index_main}    & mode-dependent growth index        \\
		\(\epsilon_{\Delta_m}^{\rm val},\epsilon_\Psi^{\rm val}\) &
		Eq.~\eqref{eq:validation_difference_main}                 & cross-solver agreement at \(n=3\)                                        \\
		\(\epsilon_{\Delta_m},\epsilon_\Psi\)                     &
		Eq.~\eqref{eq:normalized_response_main}                   &
		endpoint-normalized differences                                                                                                      \\
		\(\mathcal V_e\)                                          & Eq.~\eqref{eq:vacuum_source_main}   & weighted vacuum source             \\
		\(\mathcal M_{\Delta_m},\mathcal M_e,\mathcal M_\Psi\)    &
		Eq.~\eqref{eq:materiality_measures_main}                  &
		maxima over \(\mathcal I_a\) at fixed \(k,n\)                                                                                        \\
		\bottomrule
	\end{tabular}
\end{table}

\FloatBarrier


\bibliography{mhec_references}

@article{DenkiewiczGohar2026MHEC,
  author = {Tomasz Denkiewicz and Hussain Gohar},
  title = {Mass-to-Horizon Entropic Cosmology: A Unified Thermodynamic Pathway
           to Cosmic Acceleration},
  journal = {Phys. Rev. D},
  volume = {113},
  pages = {063564},
  year = {2026},
  doi = {10.1103/zqkb-bqth},
  eprint = {2512.22103},
  archivePrefix = {arXiv},
  primaryClass = {gr-qc},
}

@article{Planck2015Parameters,
  author = {Ade, P. A. R. and others},
  collaboration = {Planck},
  title = {{Planck} 2015 results. {XIII}. Cosmological parameters},
  journal = {Astron. Astrophys.},
  volume = {594},
  pages = {A13},
  year = {2016},
  doi = {10.1051/0004-6361/201525830},
  eprint = {1502.01589},
  archivePrefix = {arXiv},
  primaryClass = {astro-ph.CO},
}

@article{Planck2018Parameters,
  author = {Aghanim, N. and others},
  collaboration = {Planck},
  title = {{Planck} 2018 results. {VI}. Cosmological parameters},
  journal = {Astron. Astrophys.},
  volume = {641},
  pages = {A6},
  year = {2020},
  doi = {10.1051/0004-6361/201833910},
  eprint = {1807.06209},
  archivePrefix = {arXiv},
  primaryClass = {astro-ph.CO},
}

@article{ABM2017,
  author = {Albarran, I. and Bouhmadi-L{\'o}pez, Mariam and Morais, Jo{\~a}o},
  title = {Cosmological perturbations in an effective and genuinely phantom dark
           energy Universe},
  journal = {Phys. Dark Universe},
  volume = {16},
  pages = {94--108},
  year = {2017},
  doi = {10.1016/j.dark.2017.04.002},
  eprint = {1611.00392},
  archivePrefix = {arXiv},
  primaryClass = {astro-ph.CO},
}

@article{Clemson2012,
  author = {Clemson, Timothy and Koyama, Kazuya and Zhao, Gong-Bo and Maartens,
            Roy and V{\"a}liviita, Jussi},
  title = {Interacting dark energy: Constraints and degeneracies},
  journal = {Phys. Rev. D},
  volume = {85},
  pages = {043007},
  year = {2012},
  doi = {10.1103/PhysRevD.85.043007},
  eprint = {1109.6234},
  archivePrefix = {arXiv},
  primaryClass = {astro-ph.CO},
}

@article{Hu2008PPF,
  author = {Hu, Wayne},
  title = {Parametrized post-{Friedmann} signatures of acceleration in the {CMB}},
  journal = {Phys. Rev. D},
  volume = {77},
  pages = {103524},
  year = {2008},
  doi = {10.1103/PhysRevD.77.103524},
  eprint = {0801.2433},
  archivePrefix = {arXiv},
  primaryClass = {astro-ph},
}

@article{FangHuLewis2008,
  author = {Fang, Wenjuan and Hu, Wayne and Lewis, Antony},
  title = {Crossing the phantom divide with parametrized post-{Friedmann} dark
           energy},
  journal = {Phys. Rev. D},
  volume = {78},
  pages = {087303},
  year = {2008},
  doi = {10.1103/PhysRevD.78.087303},
  eprint = {0808.3125},
  archivePrefix = {arXiv},
  primaryClass = {astro-ph},
}

@article{LiZhangZhang2014PPFIDE,
  author = {Li, Yun-He and Zhang, Jing-Fei and Zhang, Xin},
  title = {Parametrized post-{Friedmann} framework for interacting dark energy},
  journal = {Phys. Rev. D},
  volume = {90},
  pages = {063005},
  year = {2014},
  doi = {10.1103/PhysRevD.90.063005},
  eprint = {1404.5220},
  archivePrefix = {arXiv},
  primaryClass = {astro-ph.CO},
}

@article{105017296233,
  author = {Luciano, Giuseppe Gaetano},
  journal = {J. High Energy Astrophys.},
  volume = {50},
  pages = {100487},
  doi = {10.1016/j.jheap.2025.100487},
  year = {2026},
  title = {Modified cosmology through generalized mass-to-horizon entropy:
           Implications for structure growth and primordial gravitational waves},
}

@article{S2212686425000408,
  author = {Boiza, Carlos G. and Bouhmadi-L{\' o}pez, Mariam},
  journal = {Phys. Dark Universe},
  volume = {48},
  pages = {101845},
  doi = {10.1016/j.dark.2025.101845},
  year = {2025},
  title = {Cosmological perturbations in a generalised axion-like dark energy
           model},
}

@article{S221268642500161X,
  author = {Bouhmadi-L{\' o}pez, Mariam and Chiang, Hsuwen and Boiza, Carlos G.},
  journal = {Phys. Dark Universe},
  volume = {49},
  pages = {101968},
  doi = {10.1016/j.dark.2025.101968},
  year = {2025},
  title = {Generalised axion-like dark energy: From theory to observations},
}

@article{S221268642500322X,
  author = {Bouhmadi-L{\' o}pez, Mariam and Ibarra-Uriondo, Be{\~ n}at},
  journal = {Phys. Dark Universe},
  volume = {50},
  pages = {102129},
  doi = {10.1016/j.dark.2025.102129},
  year = {2025},
  title = {Cosmological perturbations for smooth sign-switching dark energy
           models},
}

@article{85099357330,
  author = {Brando, Guilherme and Koyama, Kazuya and Wands, David},
  journal = {J. Cosmol. Astropart. Phys.},
  volume = {2021},
  number = {01},
  pages = {013},
  doi = {10.1088/1475-7516/2021/01/013},
  year = {2021},
  title = {Relativistic corrections to the growth of structure in modified
           gravity},
}

@article{S2212686420300601,
  author = {Di Valentino, Eleonora and Melchiorri, Alessandro and Mena, Olga and
            Vagnozzi, Sunny},
  journal = {Phys. Dark Universe},
  volume = {30},
  pages = {100666},
  doi = {10.1016/j.dark.2020.100666},
  year = {2020},
  title = {Interacting dark energy in the early 2020s: A promising solution to
           the {$H_0$} and cosmic shear tensions},
}

@article{GoharSalzano2024MHR,
  author = {Hussain Gohar and Vincenzo Salzano},
  title = {A generalized mass-to-horizon relation: a new global approach to
           entropic cosmologies and its connection to {$\Lambda$CDM}},
  journal = {Phys. Rev. D},
  volume = {109},
  pages = {084075},
  year = {2024},
  doi = {10.1103/PhysRevD.109.084075},
  eprint = {2307.06239},
  archivePrefix = {arXiv},
  primaryClass = {gr-qc},
}

@article{GoharSalzano2024Foundations,
  author = {Gohar, Hussain and Salzano, Vincenzo},
  title = {On the foundations of entropic cosmologies: Inconsistencies, possible
           solutions and dead end signs},
  journal = {Phys. Lett. B},
  volume = {855},
  pages = {138781},
  year = {2024},
  doi = {10.1016/j.physletb.2024.138781},
  eprint = {2307.01768},
  archivePrefix = {arXiv},
  primaryClass = {gr-qc},
}

@article{Valiviita2008,
  author = {V{\"a}liviita, Jussi and Majerotto, Elisabetta and Maartens, Roy},
  title = {Large-scale instability in interacting dark energy and dark matter
           fluids},
  journal = {J. Cosmol. Astropart. Phys.},
  volume = {2008},
  number = {07},
  pages = {020},
  year = {2008},
  doi = {10.1088/1475-7516/2008/07/020},
  eprint = {0804.0232},
  archivePrefix = {arXiv},
  primaryClass = {astro-ph},
}

@article{Jacobson1995,
  author = {Jacobson, Ted},
  title = {Thermodynamics of Spacetime: The {Einstein} Equation of State},
  journal = {Phys. Rev. Lett.},
  volume = {75},
  pages = {1260--1263},
  year = {1995},
  doi = {10.1103/PhysRevLett.75.1260},
  eprint = {gr-qc/9504004},
  archivePrefix = {arXiv},
  primaryClass = {gr-qc},
}

@article{CaiKim2005,
  author = {Cai, Rong-Gen and Kim, Sang Pyo},
  title = {First Law of Thermodynamics and {Friedmann} Equations of
           {Friedmann}-{Robertson}-{Walker} Universe},
  journal = {J. High Energy Phys.},
  volume = {2005},
  number = {02},
  pages = {050},
  year = {2005},
  doi = {10.1088/1126-6708/2005/02/050},
  eprint = {hep-th/0501055},
  archivePrefix = {arXiv},
  primaryClass = {hep-th},
}

@article{LymperisSaridakis2018,
  author = {Lymperis, Andreas and Saridakis, Emmanuel N.},
  title = {Modified Cosmology Through Nonextensive Horizon Thermodynamics},
  journal = {Eur. Phys. J. C},
  volume = {78},
  number = {12},
  pages = {993},
  year = {2018},
  doi = {10.1140/epjc/s10052-018-6480-y},
  eprint = {1806.04614},
  archivePrefix = {arXiv},
  primaryClass = {gr-qc},
}

@article{Saridakis2020,
  author = {Saridakis, Emmanuel N.},
  title = {Modified Cosmology Through Spacetime Thermodynamics and {Barrow}
           Horizon Entropy},
  journal = {J. Cosmol. Astropart. Phys.},
  volume = {2020},
  number = {07},
  pages = {031},
  year = {2020},
  doi = {10.1088/1475-7516/2020/07/031},
  eprint = {2006.01105},
  archivePrefix = {arXiv},
  primaryClass = {gr-qc},
}

@article{LymperisBasilakosSaridakis2021,
  author = {Lymperis, Andreas and Basilakos, Spyros and Saridakis, Emmanuel N.},
  title = {Modified Cosmology Through {Kaniadakis} Horizon Entropy},
  journal = {Eur. Phys. J. C},
  volume = {81},
  number = {11},
  pages = {1037},
  year = {2021},
  doi = {10.1140/epjc/s10052-021-09852-9},
  eprint = {2108.12366},
  archivePrefix = {arXiv},
  primaryClass = {gr-qc},
}

@article{ZamoraTsallis2022,
  author = {Zamora, D. J. and Tsallis, C.},
  title = {Thermodynamically Consistent Entropic Late-Time Cosmological
           Acceleration},
  journal = {Eur. Phys. J. C},
  volume = {82},
  number = {8},
  pages = {689},
  year = {2022},
  doi = {10.1140/epjc/s10052-022-10645-x},
  eprint = {2201.03385},
  archivePrefix = {arXiv},
  primaryClass = {gr-qc},
}

@article{NojiriOdintsovPaul2022,
  author = {Nojiri, Shin'ichi and Odintsov, Sergei D. and Paul, Tanmoy},
  title = {Early and Late Universe Holographic Cosmology from a New Generalized
           Entropy},
  journal = {Phys. Lett. B},
  volume = {831},
  pages = {137189},
  year = {2022},
  doi = {10.1016/j.physletb.2022.137189},
  eprint = {2205.08876},
  archivePrefix = {arXiv},
  primaryClass = {gr-qc},
}

@article{GengHsuLuYin2020,
  author = {Geng, Chao-Qiang and Hsu, Yan-Ting and Lu, Jhih-Rong and Yin, Lu},
  title = {Modified Cosmology Models from Thermodynamical Approach},
  journal = {Eur. Phys. J. C},
  volume = {80},
  number = {1},
  pages = {21},
  year = {2020},
  doi = {10.1140/epjc/s10052-019-7476-y},
  eprint = {1911.06046},
  archivePrefix = {arXiv},
  primaryClass = {gr-qc},
}

@article{BasilakosLymperisPetronikolouSaridakis2024,
  author = {Basilakos, Spyros and Lymperis, Andreas and Petronikolou, Maria and
            Saridakis, Emmanuel N.},
  title = {Alleviating Both {$H_0$} and {$\sigma_8$} Tensions in {Tsallis} Cosmology},
  journal = {Eur. Phys. J. C},
  volume = {84},
  number = {3},
  pages = {297},
  year = {2024},
  doi = {10.1140/epjc/s10052-024-12573-4},
  eprint = {2308.01200},
  archivePrefix = {arXiv},
  primaryClass = {gr-qc},
}

@article{EassonFramptonSmoot2011,
  author = {Easson, Damien A. and Frampton, Paul H. and Smoot, George F.},
  title = {Entropic Accelerating Universe},
  journal = {Phys. Lett. B},
  volume = {696},
  pages = {273--277},
  year = {2011},
  doi = {10.1016/j.physletb.2010.12.025},
  eprint = {1002.4278},
  archivePrefix = {arXiv},
  primaryClass = {hep-th},
}

@article{EassonFramptonSmoot2012,
  author = {Easson, Damien A. and Frampton, Paul H. and Smoot, George F.},
  title = {Entropic Inflation},
  journal = {Int. J. Mod. Phys. A},
  volume = {27},
  pages = {1250066},
  year = {2012},
  doi = {10.1142/S0217751X12500662},
  eprint = {1003.1528},
  archivePrefix = {arXiv},
  primaryClass = {hep-th},
}

@article{BasilakosPolarskiSola2012,
  author = {Basilakos, Spyros and Polarski, David and Sol{\`a}, Joan},
  title = {Generalizing the running vacuum energy model and comparing with the
           entropic-force models},
  journal = {Phys. Rev. D},
  volume = {86},
  pages = {043010},
  year = {2012},
  doi = {10.1103/PhysRevD.86.043010},
  eprint = {1204.4806},
  archivePrefix = {arXiv},
  primaryClass = {gr-qc},
}

@article{BasilakosSola2014,
  author = {Basilakos, Spyros and Sol{\`a}, Joan},
  title = {Entropic-force dark energy reconsidered},
  journal = {Phys. Rev. D},
  volume = {90},
  pages = {023008},
  year = {2014},
  doi = {10.1103/PhysRevD.90.023008},
  eprint = {1402.6594},
  archivePrefix = {arXiv},
  primaryClass = {astro-ph.CO},
}

@article{NojiriOdintsovFaraoni2021,
  author = {Nojiri, Shin'ichi and Odintsov, Sergei D. and Faraoni, Valerio},
  title = {Area-law versus {R\'enyi} and {Tsallis} black hole entropies},
  journal = {Phys. Rev. D},
  volume = {104},
  number = {8},
  pages = {084030},
  year = {2021},
  doi = {10.1103/PhysRevD.104.084030},
  eprint = {2109.05315},
  archivePrefix = {arXiv},
  primaryClass = {gr-qc},
}

@article{CimdikerDabrowskiGohar2023EPJC,
  author = {{\c C}imdiker, I. and D{\k a}browski, M. P. and Gohar, H.},
  title = {Equilibrium temperature for black holes with nonextensive entropy},
  journal = {Eur. Phys. J. C},
  volume = {83},
  number = {2},
  pages = {169},
  year = {2023},
  doi = {10.1140/epjc/s10052-023-11317-0},
  eprint = {2208.04473},
  archivePrefix = {arXiv},
  primaryClass = {gr-qc},
}

@article{WandsDeSantiagoWang2012,
  author = {Wands, David and De-Santiago, Josue and Wang, Yuting},
  title = {Inhomogeneous vacuum energy},
  journal = {Class. Quantum Grav.},
  volume = {29},
  pages = {145017},
  year = {2012},
  doi = {10.1088/0264-9381/29/14/145017},
  eprint = {1203.6776},
  archivePrefix = {arXiv},
  primaryClass = {astro-ph.CO},
}

@article{VomMarttensEtAl2017,
  author = {vom Marttens, R. F. and Casarini, L. and Hip{\'o}lito-Ricaldi, W. S. and Zimdahl, W.},
  title = {{CMB} and matter power spectra with non-linear dark-sector interactions},
  journal = {J. Cosmol. Astropart. Phys.},
  volume = {2017},
  number = {01},
  pages = {050},
  year = {2017},
  doi = {10.1088/1475-7516/2017/01/050},
  eprint = {1610.01665},
  archivePrefix = {arXiv},
  primaryClass = {astro-ph.CO},
}

@article{ZimdahlEtAl2011DecayingVacuum,
  author = {Zimdahl, W. and Borges, H. A. and Carneiro, S. and Fabris, J. C. and Hip{\'o}lito-Ricaldi, W. S.},
  title = {Non-adiabatic perturbations in decaying vacuum cosmology},
  journal = {J. Cosmol. Astropart. Phys.},
  volume = {2011},
  number = {04},
  pages = {028},
  year = {2011},
  doi = {10.1088/1475-7516/2011/04/028},
  eprint = {1009.0672},
  archivePrefix = {arXiv},
  primaryClass = {astro-ph.CO},
}

@article{CimidikerDabrowskiGohar2023CQG,
  author = {{\c C}imdiker, I. and D{\k a}browski, M. P. and Gohar, H.},
  title = {Generalized uncertainty principle impact on nonextensive black hole
           thermodynamics},
  journal = {Class. Quantum Grav.},
  volume = {40},
  pages = {145001},
  year = {2023},
  doi = {10.1088/1361-6382/acdb40},
  eprint = {2301.00609},
  archivePrefix = {arXiv},
  primaryClass = {gr-qc},
}

@article{GongWang2007,
  author = {Gong, Yungui and Wang, Anzhong},
  title = {{Friedmann} equations and thermodynamics of apparent horizons},
  journal = {Phys. Rev. Lett.},
  volume = {99},
  pages = {211301},
  year = {2007},
  doi = {10.1103/PhysRevLett.99.211301},
  eprint = {0704.0793},
  archivePrefix = {arXiv},
  primaryClass = {hep-th},
}

@article{KomatsuKimura2013,
  author = {Komatsu, Nobuyoshi and Kimura, Shigeo},
  title = {Non-adiabatic-like accelerated expansion of the late universe in
           entropic cosmology},
  journal = {Phys. Rev. D},
  volume = {87},
  pages = {043531},
  year = {2013},
  doi = {10.1103/PhysRevD.87.043531},
  eprint = {1208.2482},
  archivePrefix = {arXiv},
  primaryClass = {astro-ph.CO},
}

@article{KomatsuKimura2014,
  author = {Komatsu, Nobuyoshi and Kimura, Shigeo},
  title = {Entropic cosmology for a generalized black-hole entropy},
  journal = {Phys. Rev. D},
  volume = {88},
  pages = {083534},
  year = {2013},
  doi = {10.1103/PhysRevD.88.083534},
  eprint = {1307.5949},
  archivePrefix = {arXiv},
  primaryClass = {astro-ph.CO},
}

@article{KomatsuKimura2014LambdaType,
  author = {Komatsu, Nobuyoshi and Kimura, Shigeo},
  title = {Evolution of the universe in entropic cosmologies via different
           formulations},
  journal = {Phys. Rev. D},
  volume = {89},
  pages = {123501},
  year = {2014},
  doi = {10.1103/PhysRevD.89.123501},
  eprint = {1402.3755},
  archivePrefix = {arXiv},
  primaryClass = {astro-ph.CO},
}

@article{Bardeen1980,
  author = {Bardeen, James M.},
  title = {Gauge-invariant cosmological perturbations},
  journal = {Phys. Rev. D},
  volume = {22},
  number = {8},
  pages = {1882--1905},
  year = {1980},
  doi = {10.1103/PhysRevD.22.1882},
}

@article{KodamaSasaki1984,
  author = {Kodama, Hideo and Sasaki, Misao},
  title = {Cosmological Perturbation Theory},
  journal = {Prog. Theor. Phys. Suppl.},
  volume = {78},
  pages = {1--166},
  year = {1984},
  doi = {10.1143/PTPS.78.1},
}

@article{MaBertschinger1995,
  author = {Ma, Chung-Pei and Bertschinger, Edmund},
  title = {Cosmological Perturbation Theory in the Synchronous and Conformal
           {Newtonian} Gauges},
  journal = {Astrophys. J.},
  volume = {455},
  pages = {7--25},
  year = {1995},
  doi = {10.1086/176550},
  eprint = {astro-ph/9506072},
  archivePrefix = {arXiv},
}

@article{MalikWands2005,
  author = {Malik, Karim A. and Wands, David},
  title = {Adiabatic and entropy perturbations with interacting fluids and
           fields},
  journal = {J. Cosmol. Astropart. Phys.},
  volume = {2005},
  number = {02},
  pages = {007},
  year = {2005},
  doi = {10.1088/1475-7516/2005/02/007},
  eprint = {astro-ph/0411703},
  archivePrefix = {arXiv},
  primaryClass = {astro-ph},
}

@article{Chluba2014Temperature,
  author = {Chluba, Jens},
  title = {Tests of the {CMB} temperature--redshift relation,
           {CMB} spectral distortions and why adiabatic
           photon production is hard},
  journal = {Mon. Not. R. Astron. Soc.},
  volume = {443},
  number = {3},
  pages = {1881--1888},
  year = {2014},
  doi = {10.1093/mnras/stu1260},
  eprint = {1405.1277},
  archivePrefix = {arXiv},
  primaryClass = {astro-ph.CO}
}

@article{ZhangLeeGeng2019RVM,
  author = {Zhang, Jin-Jun and Lee, Chung-Chi and Geng, Chao-Qiang},
  title = {Observational constraints on running vacuum model},
  journal = {Chin. Phys. C},
  volume = {43},
  number = {2},
  pages = {025102},
  year = {2019},
  doi = {10.1088/1674-1137/43/2/025102},
  eprint = {1812.06710},
  archivePrefix = {arXiv},
  primaryClass = {astro-ph.CO}
}

\end{document}